\documentclass[final,3p,times]{elsarticle}

\usepackage{bm}
\usepackage{tabularx}
\usepackage{multirow}
\usepackage{amsmath}
\usepackage{bbm}
\usepackage[colorlinks=true, pdfstartview=FitV, linkcolor=black, citecolor= black, urlcolor= black]{hyperref}
\usepackage{textcomp}
\usepackage{overcite}
\usepackage{footnpag}			      	
\usepackage[export]{adjustbox}
\usepackage{amssymb}
\usepackage{physics}
\usepackage{wrapfig}
\usepackage{booktabs}
\usepackage{caption}
\usepackage{subcaption}
\usepackage{multirow}
\usepackage{verbatim}
\usepackage{mathrsfs}

\journal{Acta Astronautica}

\begin{document}

\begin{frontmatter}



\title{Information-Driven Design of Cislunar Orbital Architectures for Lunar Surface Observation}


\author[1]{Vivek Muralidharan} 
\ead{vmuralidharan@fit.edu}
\affiliation[1]{organization={Department of Aerospace, Physics and Space Sciences, Florida Institute of Technology},
            addressline={150 W. University Blvd.}, 
            city={Melbourne},
            postcode={32901}, 
            state={FL},
            country={USA},
            }

\author[2]{Smriti Nandan Paul} 
\ead{smritinandan.paul@mst.edu}
\affiliation[2]{organization={Department of Mechanical and Aerospace Engineering, Missouri University of Science and Technology},
            addressline={300 W. 13th St.}, 
            city={Rolla},
            postcode={65409}, 
            state={MO},
            country={USA},
            }
            
\begin{abstract}
This study develops an information-driven framework for designing resonant cislunar spacecraft constellations for repeated observation and characterization of lunar surface targets. Synodic-resonant periodic orbits are used to generate approximately recurring Sun-Moon-spacecraft geometries for observations of selected lunar targets, including Shackleton Crater and other regions of scientific interest. A measurement model combining hypothetical range and Hapke-based reflectance is formulated to characterize lunar surface topographic and photometric parameters. The resulting Fisher information matrices quantify the information content of the assumed measurements, with E-optimality adopted as the constellation design criterion to improve the weakest observable parameter combination across all selected targets. A multistart greedy-and-exchange optimization algorithm is employed to identify high-performing constellation architectures comprising one to six spacecraft through the selection of resonant periodic orbits and initial spacecraft phases. This preliminary design study evaluates the architectures over two lunar synodic periods in the Earth-Moon CR3BP using idealized surface patches without terrain-induced shadowing, constant measurement noise, and a heuristic search. The results reveal substantial differences in information content across lunar target locations and diminishing incremental gains in E-optimality over the investigated constellation sizes. In particular, certain constellation architectures achieve higher E-optimality scores despite having fewer valid observations, demonstrating that observation quantity alone is insufficient to characterize the information available for surface-state estimation. The proposed framework establishes a direct connection between cislunar orbital dynamics and quantitative lunar surface observability, providing a foundation for information-driven constellation design, spacecraft sensor tasking, and surface-state estimation.
\end{abstract}

\begin{graphicalabstract}
\includegraphics[width=0.99\linewidth]{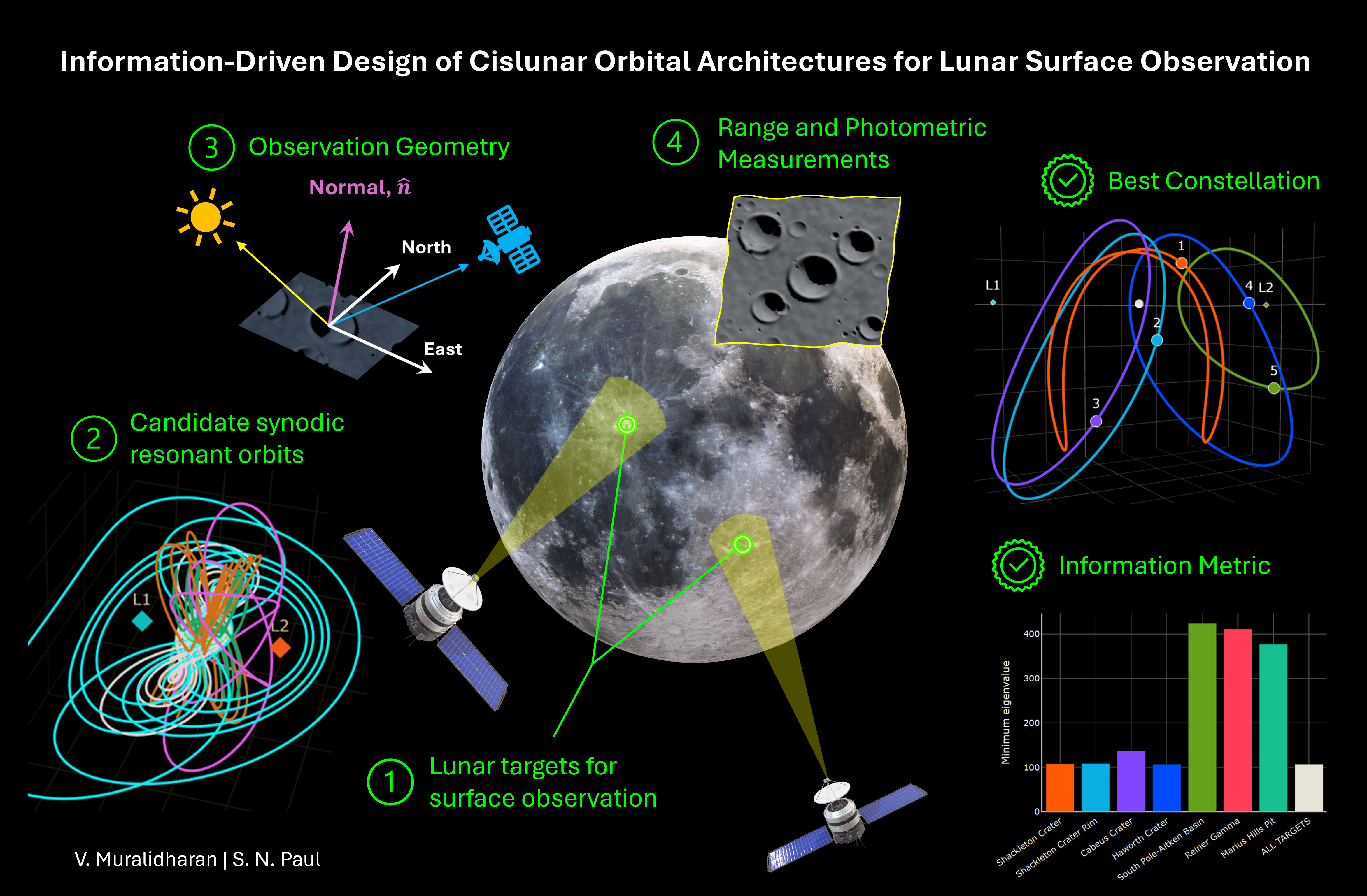}
\end{graphicalabstract}

\begin{highlights}
\item Information-driven design of synodic-resonant cislunar constellations.
\item Fisher information analysis of coupled lunar topographic and photometric parameters.
\item Diminishing E-optimality gains across one- to six-spacecraft architectures.
\item Distinct resonant orbit and phase combinations yield comparable E-optimality.
\end{highlights}

\begin{keyword}

Synodic-Resonant Periodic Orbits \sep
Fisher Information Matrix \sep
E-Optimal Experimental Design \sep
Lunar Surface Observation \sep
Spacecraft Constellation Optimization \sep
Hapke Photometric Model 



\end{keyword}

\end{frontmatter}



\section{Introduction}

Lunar surface imaging and photometric characterization play an important role in understanding the Moon's composition, geological history, surface evolution, and distribution of volatile resources. These investigations are particularly relevant to the lunar south polar region, where permanently shadowed regions may preserve water ice and other volatiles, while nearby elevated terrain can experience prolonged periods of solar illumination. NASA's Lunar Reconnaissance Orbiter (LRO) and the ShadowCam instrument aboard the Korea Pathfinder Lunar Orbiter have demonstrated the scientific value of observing illuminated and permanently shadowed lunar terrain, including regions surrounding Shackleton Crater \cite{mahanti2023preliminary,robinson2012exploring}.Near the lunar poles, low solar elevation and rugged local topography make such observations difficult. The availability and quality of lunar surface observations therefore depend strongly on the relative Sun-target-observer geometry \cite{speyerer2013persistently,mazarico2011illumination}.

Beyond surface imaging, an important scientific objective is to infer physical properties such as local elevation, surface gradients, and photometric characteristics from the acquired measurements. These quantities are inherently coupled in optical observations, as variations in apparent brightness may arise from differences in surface orientation, illumination, viewing direction, or intrinsic scattering properties. Hapke-type photometric models, for instance, describe surface reflectance as a nonlinear function of solar incidence, observer emission, and phase angles, together with parameters characterizing the scattering behavior of the surface material \cite{helfenstein1987photometric,hapke1981bidirectional}. Consequently, observations acquired from a limited range of geometries may not provide sufficient information to independently estimate topographic and photometric parameters.

These considerations motivate observation architectures that provide frequent access to lunar surface targets together with diverse and complementary illumination and viewing geometries. Repeated measurements from similar geometries may improve precision along already well-constrained parameter directions, while observations with complementary sensitivities can enhance the observability of weakly constrained parameter combinations. Conventional metrics such as observation frequency and target visibility duration do not explicitly account for these distinctions. An information-based approach provides a means of quantifying the contribution of individual measurements toward estimating the desired surface properties.

Cislunar space offers a diverse range of orbital trajectories for lunar surface observation. Periodic orbit families within the Earth-Moon circular restricted three-body problem (CR3BP), including Lyapunov, halo, butterfly, dragonfly, distant retrograde orbits (DROs), and distant prograde orbits (DPOs), exhibit distinct spatial characteristics and orbital periods. Missions such as CAPSTONE have further demonstrated the feasibility of spacecraft operations in near-rectilinear halo orbits \cite{agasid2025cislunar}. Of particular interest are synodic-resonant periodic orbits, whose orbital periods are commensurate with the lunar synodic period. Such trajectories generate approximately recurring Sun-Moon-spacecraft geometries, providing predictable opportunities for repeated lunar surface observations \cite{gupta2024cislunar}. Different periodic orbits and initial phases produce distinct temporal distributions of viewing geometries. Orbit selection, constellation size, and spacecraft phasing therefore constitute a coupled design problem.

Previous investigations of cislunar spacecraft constellations have considered performance metrics such as target visibility, coverage, navigation accuracy, and communication availability \cite{gao2020coverage,pasquale2022cislunar,grebow2008multibody}. Information-based optimization techniques have also been investigated in the context of cislunar optical observation and space-domain awareness, primarily with an emphasis on estimating or tracking the states of space objects \cite{paul2025advancing,xue2024review}. However, the relationship between resonant cislunar orbital geometry and the information available for estimating lunar surface properties remains comparatively less explored. 

These considerations motivate the following research questions:
\begin{itemize}
    \item Which combinations of synodic-resonant periodic orbits and spacecraft phases improve the weakest observable surface-state parameter directions across multiple lunar targets?

    \item How do information content and theoretical estimation uncertainty vary across geographically distinct lunar targets, and how do they relate to the number of available observations?

    \item How does constellation size influence the selected orbital architecture and the achievable information content?
\end{itemize}

To address these questions, this study develops an information-driven framework for designing cislunar spacecraft constellations using synodic-resonant periodic orbits. A combined range and Hapke-based reflectance measurement model is formulated, and Fisher information analysis is employed to characterize the observability of lunar surface topographic and photometric parameters. A multistart greedy-and-exchange optimization algorithm, driven by an E-optimality criterion, is used to identify high-performing architectures comprising one to six spacecraft. Detailed analyses of the three- and five-spacecraft configurations over two lunar synodic periods examine information accumulation, observation opportunities, and theoretical estimation uncertainties. A comparative assessment across constellation sizes further investigates the relationship between orbital architecture, observation quantity, and achievable information content.

\section{Spacecraft Dynamics}
\label{sec:spacecraft_dynamics}

The spacecraft trajectories are modeled using the Earth-Moon circular restricted three-body problem (CR3BP), which provides a dynamical framework for investigating spacecraft motion under the combined gravitational influence of the Earth and Moon. In this formulation, the Earth and Moon are assumed to follow circular orbits about their common barycenter, while the spacecraft is treated as a massless third body that does not influence the motion of the primaries \cite{muralidharan2023stretching}.

The equations of motion are expressed in the Earth-Moon barycentric rotating frame $\mathcal{R}$, with its origin at the system barycenter. The $x$-axis is directed from the Earth toward the Moon, the $z$-axis is aligned with the angular momentum vector of the primaries, and the $y$-axis completes the right-handed coordinate system. Consequently, the Earth and Moon remain stationary along the rotating $x$-axis. The CR3BP mass parameter is defined as \begin{equation}
    \mu=\frac{m_M}{m_E+m_M}= 0.01215058560962404
    \label{eq:cr3bp_mu}
\end{equation}
where $m_E$ and $m_M$ denote the masses of the Earth and Moon, respectively. The system is nondimensionalized using the characteristic length $L^*=389{,}703$ km, corresponding to the assumed constant Earth-Moon separation, and the characteristic time is $T^*=382{,}981$ s \cite{jpl_periodic_orbits}. 
The nondimensional time is $\tau=t/T^*$, where $t$ denotes dimensional time. The dimensional rotation rate is $n=1/T^*$, corresponding to a modeled period of $2\pi T^*$. The nondimensional rotation rate is unity. The Earth and Moon are located at
\begin{equation}
    \bar r_E =
    \begin{bmatrix}
        -\mu&0&0
    \end{bmatrix}^T
 \end{equation}
 and
 \begin{equation}
    \bar r_M =
    \begin{bmatrix}
        1-\mu &0&0
    \end{bmatrix}^T
    \label{eq:cr3bp_primaries}
\end{equation}
respectively. For spacecraft $a$, let its nondimensional position in the rotating frame be
\begin{equation}
    \bar r_a=
    \begin{bmatrix}
        x & y & z
    \end{bmatrix}^{T}
    \label{eq:cr3bp_position}
\end{equation}
and the corresponding distances from the Earth and Moon are given by
\begin{equation}
    r_{E,a}    =     \sqrt{(x+\mu)^2+y^2+z^2}
    \label{eq:cr3bp_earth_distances}
\end{equation}
and
\begin{equation}
    r_{M,a} =  \sqrt{(x-1+\mu)^2+y^2+z^2}
    \label{eq:cr3bp_moon_distances}
\end{equation}
respectively. Introduce the effective potential function as
\begin{equation}
    \Omega(x,y,z)
    =
    \frac{1}{2}(x^2+y^2)
    +\frac{1-\mu}{r_{E,a}}
    +\frac{\mu}{r_{M,a}}
    \label{eq:cr3bp_potential}
\end{equation}
and therefore, the nondimensional equations of motion are
\begin{equation}
   \begin{aligned}
    \ddot x-2\dot y
    &=\frac{\partial\Omega}{\partial x} \\
    \ddot y+2\dot x
    &=\frac{\partial\Omega}{\partial y} \\
    \ddot z
    &=\frac{\partial\Omega}{\partial z} 
\end{aligned} 
    \label{eq:cr3bp_eom}
\end{equation}
where overdots denote differentiation with respect to nondimensional time $\tau$. The Coriolis terms arise from the rotation of the reference frame, while the effective potential incorporates the gravitational attraction of both primaries and the centrifugal contribution. The nondimensional spacecraft position and velocity are converted to dimensional quantities in the rotating frame by scaling them with the characteristic length $L^*$ and velocity $L^*/T^*$, respectively. The CR3BP admits an integral of motion known as the Jacobi constant, expressed as 
\begin{equation}
    C_J
    =
    2\Omega(x,y,z)
    -
    \left(
        \dot x^2+\dot y^2+\dot z^2
    \right)
    \label{eq:cr3bp_jacobi}
\end{equation}
which is conserved along a spacecraft trajectory and provides a useful quantity for characterizing the dynamical energy level and verifying numerical propagation. The spacecraft position in the Moon-centered rotating frame is obtained by translating the origin of the Earth-Moon barycentric rotating frame $\mathcal{R}$ to the Moon's center, while retaining the same orientation of the coordinate axes \cite{muralidharan2023rendezvous}.

The CR3BP admits several families of periodic trajectories, including Lyapunov, halo, butterfly, dragonfly, and distant retrograde orbits. These trajectories provide a range of spatial configurations and characteristic orbital periods suitable for investigating cislunar observation architectures. In the present analysis, the Sun is included in the illumination geometry but its gravitational influence on spacecraft motion is neglected. The selection of periodic trajectories satisfying the prescribed lunar synodic resonance conditions is discussed in Section \ref{sec:synodic_orbits}.

\section{Lunar Surface Targets and State Representation
}
\label{sec:surface_targets}

\subsection{Selection of Lunar Surface Targets}
\label{sec:target_locations}

A set of geographically distinct and scientifically relevant lunar surface targets is selected to investigate the influence of target location, illumination conditions, and viewing geometry on the information content of cislunar observations. The selected sites include Shackleton Crater and a representative point on its rim, Cabeus Crater, Haworth Crater, the South Pole-Aitken Basin, Reiner Gamma, and the Marius Hills Pit. These locations encompass both polar and nonpolar regions, providing a diverse range of illumination and observation geometries for evaluating candidate spacecraft constellations.

\begin{figure*}[h!]
    \centering
    \begin{subfigure}{0.99\linewidth}
        \centering
        \includegraphics[width=0.5\linewidth,trim={0cm 0cm 0cm 0cm},clip]{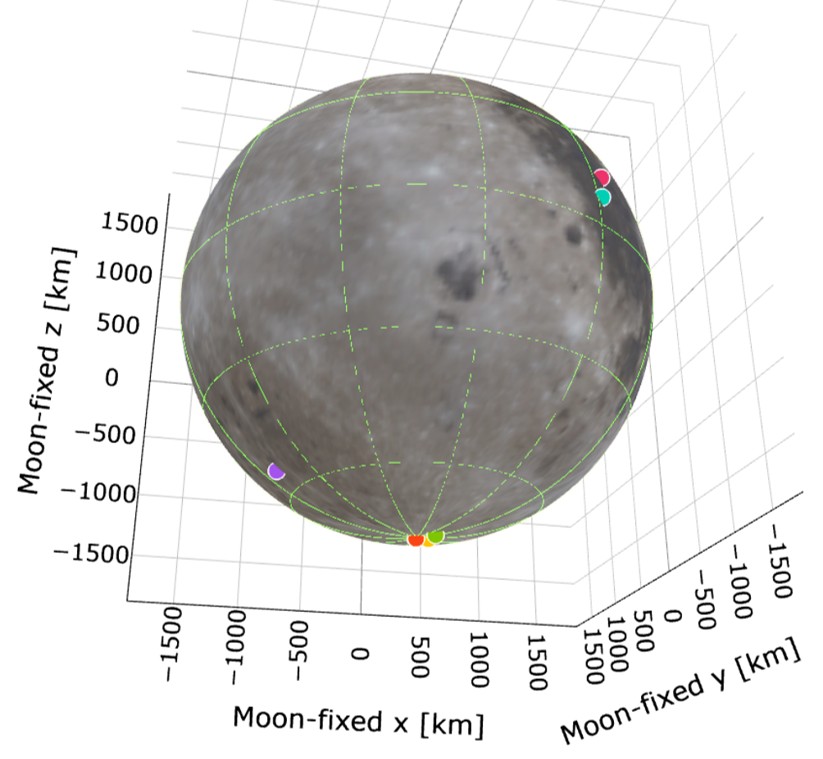}
        \caption{Globe view.}
        \label{fig:lunar_spherical}
    \end{subfigure}

    \vspace{0.3cm}
    \begin{subfigure}{0.99\linewidth}
        \centering
        \includegraphics[width=0.85\linewidth,trim={0cm 0cm 0cm 0cm},clip]{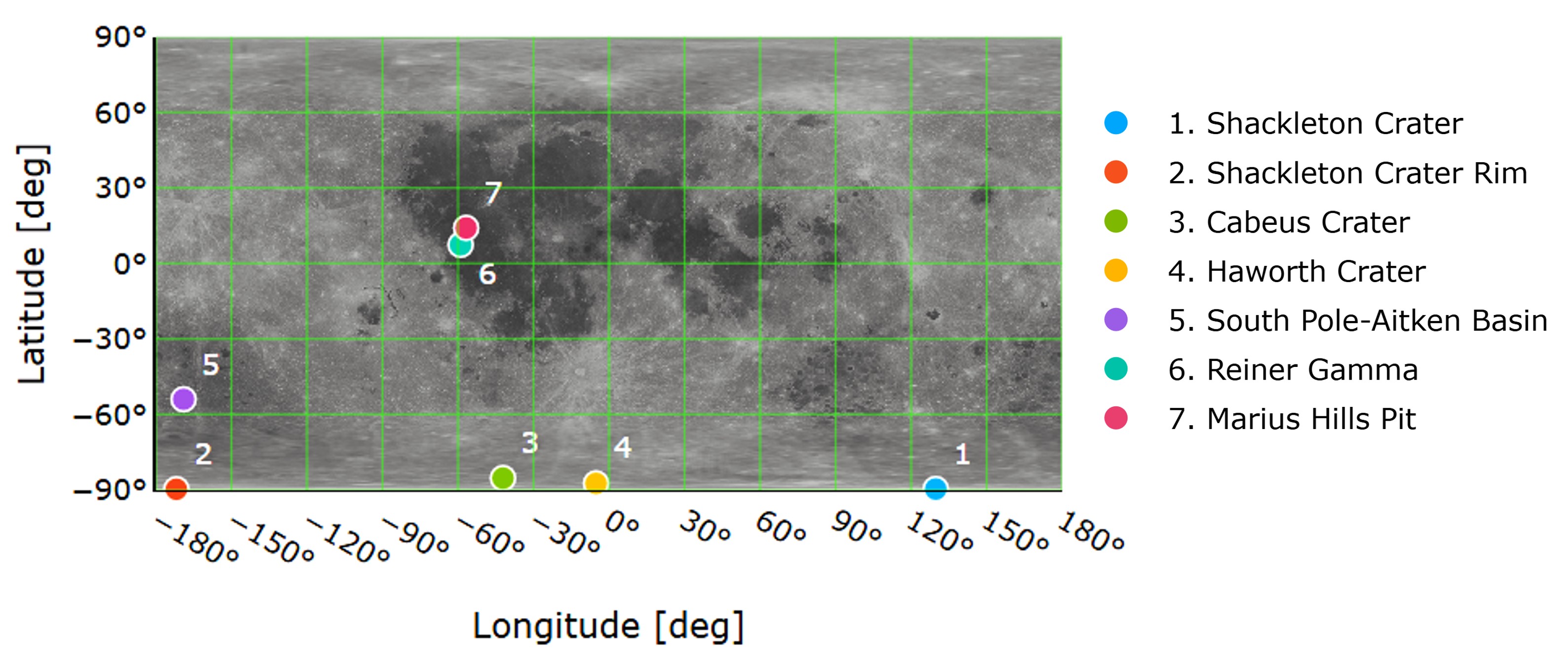}
        \caption{Rectangular projection.}
        \label{fig:lunar_flat}
    \end{subfigure}
    \caption{Locations of the selected lunar surface targets.}
    \label{fig:lunar_mercator}
\end{figure*}

The geographic coordinates of the selected targets are summarized in Table~\ref{tab:sites}, and their spatial distribution across the lunar surface is illustrated in Fig.~\ref{fig:lunar_mercator}. Each target is represented by a localized surface patch defined by its planetocentric latitude and east-positive longitude in the Moon body-fixed frame. Latitude is measured positive northward, while longitude is measured positive eastward, ranging from $180^\circ\mathrm{W}$ to $180^\circ\mathrm{E}$. The coordinates are fixed throughout the analysis, while the elevation, local surface gradients, and photometric properties of each patch constitute the unknown parameters to be estimated.

The adopted coordinates are reference locations from the literature. They are not surveyed control points. Each patch represents the local surface properties of its selected location and does not capture the complete topography or spatial variability of the corresponding geological feature. For example, the selected Shackleton rim location is a single point on the crater rim, and the South Pole-Aitken Basin and Marius Hills Pit targets are small local patches without three-dimensional terrain. Shackleton, Cabeus and Haworth craters contain permanently shadowed regions. In this study their center coordinates serve only as representative polar locations, and terrain-induced shadowing is neglected. This simplified representation enables a consistent comparison of observation geometries and information content across geographically diverse lunar targets.

\begin{table*}[h!]
\centering\small
\caption{Lunar surface targets and their simplified representations. Terrain-induced shadowing is neglected.}
\label{tab:sites}
\begin{tabular}{@{}lrrp{4.9cm}@{}}
\toprule
Target & Latitude  & Longitude & Representation \\
\midrule
Shackleton Crater \cite{USGS_Shackleton}
    & $89.67^\circ$ S & $129.78^\circ$ E & Crater-center patch \\
Shackleton Crater Rim \cite{NASA_LunarSurfaceDataBook}
    & $89.77^\circ$ S & $171.87^\circ$ W & Reference rim-site patch \\
Cabeus Crater \cite{USGS_Cabeus}
    & $85.33^\circ$ S & $42.13^\circ$ W & Crater-center patch \\
Haworth Crater \cite{USGS_Haworth}
    & $87.45^\circ$ S & $5.17^\circ$ W & Crater-center patch \\
South Pole-Aitken Basin \cite{byrne2008_SPA}
    & $54.00^\circ$ S & $169.00^\circ$ W & Representative basin-center patch \\
Reiner Gamma \cite{USGS_ReinerGamma}
    & $7.39^\circ$ N & $58.96^\circ$ W & Albedo-feature center patch \\
Marius Hills Pit \cite{LROC_MariusPit}
    & $14.09^\circ$ N & $56.77^\circ$ W & Pit-location patch \\
\bottomrule
\end{tabular}
\end{table*}

\subsection{Coordinate Frame Representation}
\label{sec:frames_surface}

The spacecraft trajectories are propagated in the Earth-Moon barycentric rotating frame, denoted by $\mathcal{R}$, whereas the locations of the lunar surface targets are specified by fixed latitude-longitude coordinates in a Moon body-fixed frame, denoted by $\mathcal{B}$. A time-dependent lunar orientation model is therefore required to express the surface geometry in the same frame as the spacecraft trajectories. 

For target $j$, let $\varphi_j$ and $\mathcal{L}_j$ denote planetocentric latitude and east-positive longitude, respectively. The corresponding east $\hat{\bm e}_{E,j}^{\mathcal{B}}$, north $\hat{\bm e}_{N,j}^{\mathcal{B}}$ and outward radial up $\hat{\bm e}_{U,j}^{\mathcal{B}}$ unit vectors form the local orthonormal east-north-up triad in the body-frame (denoted by superscript $\mathcal{B}$) as
\begin{equation}
    \begin{aligned}
        \hat{\bm e}_{E,j}^{\mathcal{B}} &=\begin{bmatrix}
         -\sin\mathcal{L}_j  \\ \cos\mathcal{L}_j\\ 0
        \end{bmatrix} \qquad \\
        \hat{\bm e}_{N,j}^{\mathcal{B}} &=
        \begin{bmatrix}
         -\sin\varphi_j\cos\mathcal{L}_j \\ -\sin\varphi_j\sin\mathcal{L}_j \\ \cos\varphi_j
        \end{bmatrix} \qquad \\
        \hat{\bm e}_{U,j}^{\mathcal{B}} &= \begin{bmatrix}
        \cos\varphi_j\cos\mathcal{L}_j \\
        \cos\varphi_j\sin\mathcal{L}_j \\
            \sin\varphi_j
        \end{bmatrix}
    \end{aligned}
\label{eq:local_surface_basis}
\end{equation}
where $\hat{\bm e}_{E,j}^{\mathcal{B}}$ and $\hat{\bm e}_{N,j}^{\mathcal{B}}$ span its local tangent plane, while $\hat{\bm e}_{U,j}^{\mathcal{B}}$ is normal to the reference spherical surface \cite{sanz2013gnss}. Let $\mathbb{C}_{\mathcal{B}}^{\mathcal{R}}(t)$ denote the direction cosine matrix, such that
\begin{equation}
    \bar v^{\mathcal{R}}=\mathbb{C}_{\mathcal{B}}^{\mathcal{R}}(t) \; \bar v^{\mathcal{B}}
\end{equation}
and maps a vector $\bar v$ expressed in $\mathcal{B}$ into the Earth-Moon rotating frame $\mathcal{R}$. The lunar orientation is represented here by the analytic attitude model
\begin{equation}
    \mathbb{C}_{\mathcal{B}}^{\mathcal{R}}(t)
    =
    R_z\!\left(\Psi-nt\right) \;
    R_y\!\left(\beta\right) \;
    R_z\!\left(\pi+\ell-\Psi +nt\right)
\label{eq:attitude}
\end{equation}
where $R_k(\vartheta)$ denotes a right-handed active rotation through an angle $\vartheta$ about an axis $k$, $\Psi$ is the lunar pole precession angle, $\beta$ is the pole tilt, $\ell$ represents longitudinal libration, and $n$ is the dimensional rotation rate of the adopted CR3BP \cite{rambaux2011moon,park2021jpl}.

The lunar pole precession has a period of approximately 6798 days \cite{stys2018cassini}, while the periodic variations in pole tilt and physical longitudinal libration have small amplitudes (of the order $\lesssim 0.03^\circ$) \cite{Roncoli2005lunar}. Given the relatively short observation horizon (approximately 59 days), these variations are neglected, while the time dependence associated with the rotating frame is retained.  Accordingly, assuming the initial pole node $\Phi_0=0$,
\begin{equation}
    \Psi(t)\approx 0,\qquad
    \beta(t)\approx\beta_0,\qquad
    \ell(t)\approx 0
\end{equation}
which simplifies Eq.~\eqref{eq:attitude} to
\begin{equation}
    \mathbb{C}_{\mathcal{B}}^{\mathcal{R}}(t)=R_z(-nt)\;\; R_y(\beta_0) \;\; R_z(\pi+nt)
    \label{eq:attitude_simplified}
\end{equation}
where the rotation by $\pi$ establishes the nominal Earth-facing orientation of the Moon, such that the body-fixed $+x$ axis, corresponding to the surface location at $0^\circ$ latitude and $0^\circ$ longitude, points approximately toward Earth (along the rotating-frame $-x$ direction). The constant pole tilt $\beta_0$ accounts for the inclination of the lunar equatorial plane relative to the Earth-Moon orbital plane.

The mean lunar pole tilt relative to the Earth-Moon orbital plane is adopted as $\beta_0=6.688^\circ$. Since illumination of the lunar south polar region is of primary interest, the present analysis adopts illumination conditions representative of lunar south-polar summer, with the subsolar latitude held constant at $1.543^\circ$S throughout the observation horizon of two lunar synodic periods. This simplifying assumption provides favorable and consistent seasonal illumination conditions, allowing the analysis to isolate the influence of spacecraft orbital geometry and phasing on information content while neglecting seasonal variations and secondary illumination effects. The solar longitude continues to evolve in accordance with the lunar synodic period. During other seasons, certain south-polar targets may receive little or no direct sunlight, limiting photometric observations and the information available for surface characterization. The orientation and illumination parameters adopted in the analysis are summarized in Table~\ref{tab:attitude}.

\begin{table*}[h!]
\centering
\caption{Orientation and illumination assumptions throughout the numerical analysis. Angles are converted to radians in the equations.}
\label{tab:attitude}
\begin{tabular}{lll}
\toprule
Parameter & Symbol & Value \\
\midrule
Mean pole tilt relative to Earth-Moon plane \cite{stys2018cassini}& $\beta_0$ & $6.688^\circ$ \\
Initial pole node & $\Psi_0$ & $0^\circ$ \\
Lunar sidereal orbit period \cite{gupta2024cislunar} & $T_\ell$ & 27.322 days \\
Lunar synodic orbit period \cite{Montenbruck1998} & $T_\odot$ & 29.531 days \\
Adopted constant subsolar latitude 
    & $\beta_\odot$ & $-1.543^\circ$ \\
Initial lunar body-frame solar longitude & $\mathcal{L}_{\odot,0}$ & $180^\circ$ \\
Initial inertial-axis rotation angle & $\theta_0$ & $0^\circ$ \\
\bottomrule
\end{tabular}
\end{table*}

\subsection{Target Surface Positioning}
The lunar surface target locations are defined in the lunar body-fixed frame and subsequently transformed into the Earth-Moon rotating frame $\mathcal R$, which serves as the working reference frame for the analysis.
The simplified DCM offers a direct mapping of the local surface triad in the rotating frame. This follows from
\begin{equation}
\begin{bmatrix}
\hat{\bm e}_{E,j}^{\mathcal{R}} , &
\hat{\bm e}_{N,j}^{\mathcal{R}} , &
\hat{\bm e}_{U,j}^{\mathcal{R}}
\end{bmatrix}
=
\mathbb{C}_{\mathcal{B}}^{\mathcal{R}}(t)
\begin{bmatrix}
\hat{\bm e}_{E,j}^{\mathcal{B}} , &
\hat{\bm e}_{N,j}^{\mathcal{B}} ,&
\hat{\bm e}_{U,j}^{\mathcal{B}}
\end{bmatrix}
\label{eq:rotated_surface_basis}
\end{equation}
where each column represents the corresponding local eastward, northward, and upward unit vector expressed in the respective reference frame. The transformation preserves the orthonormality of the local surface triad. In barycentric rotating coordinates, the center of the Moon is
\begin{equation}
    \bar r_M^{\mathcal{R}}
    =
    \begin{bmatrix}
        1-\mu\\
        0\\
        0
    \end{bmatrix}
\label{eq:moon_center}
\end{equation}
where $\mu$ is the Earth-Moon mass parameter. If $R_M=1{,}737{.}1$ km denotes the adopted lunar reference radius \cite{jpl_periodic_orbits} and $h_j$ is the radial elevation of target $j$ relative to this reference sphere, the target position is
\begin{equation}
    \bar r_j^{\mathcal{R}}
    =
    \bar r_M^{\mathcal{R}}
    +(R_M+h_j)\; \hat{\bm e}_{U,j}^{\mathcal{R}}
\label{eq:targetposition}
\end{equation}
where all quantities are converted to the nondimensional units with the corresponding normalization factor and are expressed in the rotating frame $\mathcal R$. 

The local surface orientation is parameterized  independently through the eastward and northward gradients $p_j$ and $q_j$. Locally, the surface is written in tangent-plane coordinates as
\begin{equation}
    z_{\rm loc}
    =
    h_j+p_j\xi_E+q_j\xi_N
\label{eq:local_surface_model}
\end{equation}
where $\xi_E$ and $\xi_N$ are displacements along the local east and north directions. Consequently, positive $p_j$ corresponds to increasing elevation toward the east and tilts the outward normal toward the west; similarly, positive $q_j$ tilts the normal toward the south. The associated unit surface normal is
\begin{equation}
    \hat{\bm n}_j^{\mathcal{R}}
    =
    \frac{
        \hat{\bm e}_{U,j}^{\mathcal{R}}
        -p_j\hat{\bm e}_{E,j}^{\mathcal{R}}
        -q_j\hat{\bm e}_{N,j}^{\mathcal{R}}
    }
    {\sqrt{1+p_j^2+q_j^2}}
\label{eq:normal}
\end{equation}
where $\hat{\bm n}_j^{\mathcal{R}}$ is expressed in the rotating frame $\mathcal R$. For $p_j=q_j=0$, the local normal reduces to the radial direction $\hat{\bm e}_{U,j}^{\mathcal{R}}$. The combined surface tilt given by
\begin{equation}
    \gamma_j
    =
    \tan^{-1}\!\left(\sqrt{p_j^2+q_j^2}\right)
\end{equation}
is the angle relative to the radial direction.

Importantly, $h_j$ changes the physical location of the patch center, whereas $p_j$ and $q_j$ modify only its orientation. Thus, variations in the surface gradients rotate the local normal without translating the patch center. This distinction becomes important in the measurement model: elevation affects the target-spacecraft range and viewing direction, while the surface gradients influence the photometric geometry primarily through the local incidence and emission angles.

\section{Solar Illumination, Viewing Geometry, and Observation Criteria}
\label{sec:observation_geometry}

\subsection{Solar Illumination}
Over the observation interval, the Sun is approximated as a distant source with parallel incident rays. Its longitude and unit direction 
in the lunar body-fixed frame $\mathcal{B}$ are prescribed by
\begin{equation}
\begin{aligned}
    \mathcal{L}_\odot(t)
    &= \mathcal{L}_{\odot,0}
    -2\pi \frac{t_d}{T_\odot} \\
    \hat{\bm{s}}^{\mathcal{B}}(t)
    &=
    \begin{bmatrix}
        \cos\beta_\odot\;\cos\mathcal{L}_\odot(t)\\
        \cos\beta_\odot\;\sin\mathcal{L}_\odot(t)\\
        \sin\beta_\odot
    \end{bmatrix}
\end{aligned}
    \label{eq:sun_direction}
\end{equation}
where $t_d=t/86{,}400$ is dimensional time in days, 
$\mathcal{L}_{\odot,0}$ is the initial body-fixed solar longitude, and $T_\odot$ is the lunar synodic period in days. The subsolar latitude, $\beta_\odot=-1.543^\circ$, is held constant throughout the observation horizon. The unit vector $\hat{\bm{s}}^{\mathcal{B}}$ points from the Moon toward the Sun. The solar direction in the Earth-Moon rotating frame is then obtained as
\begin{equation}
    \hat{\bm{s}}^{\mathcal{R}}(t)
    =
    \mathbb{C}_{\mathcal{B}}^{\mathcal{R}}(t) \;
    \hat{\bm{s}}^{\mathcal{B}}(t)
    \label{eq:constant_subsolar_latitude}
\end{equation}
which is used in the subsequent computation of the illumination and viewing geometry.

\subsection{Viewing Geometry}

\begin{figure*}[h!]
    \centering
    \includegraphics[width=0.75\linewidth,trim={1cm 0cm 0cm 0cm},clip]{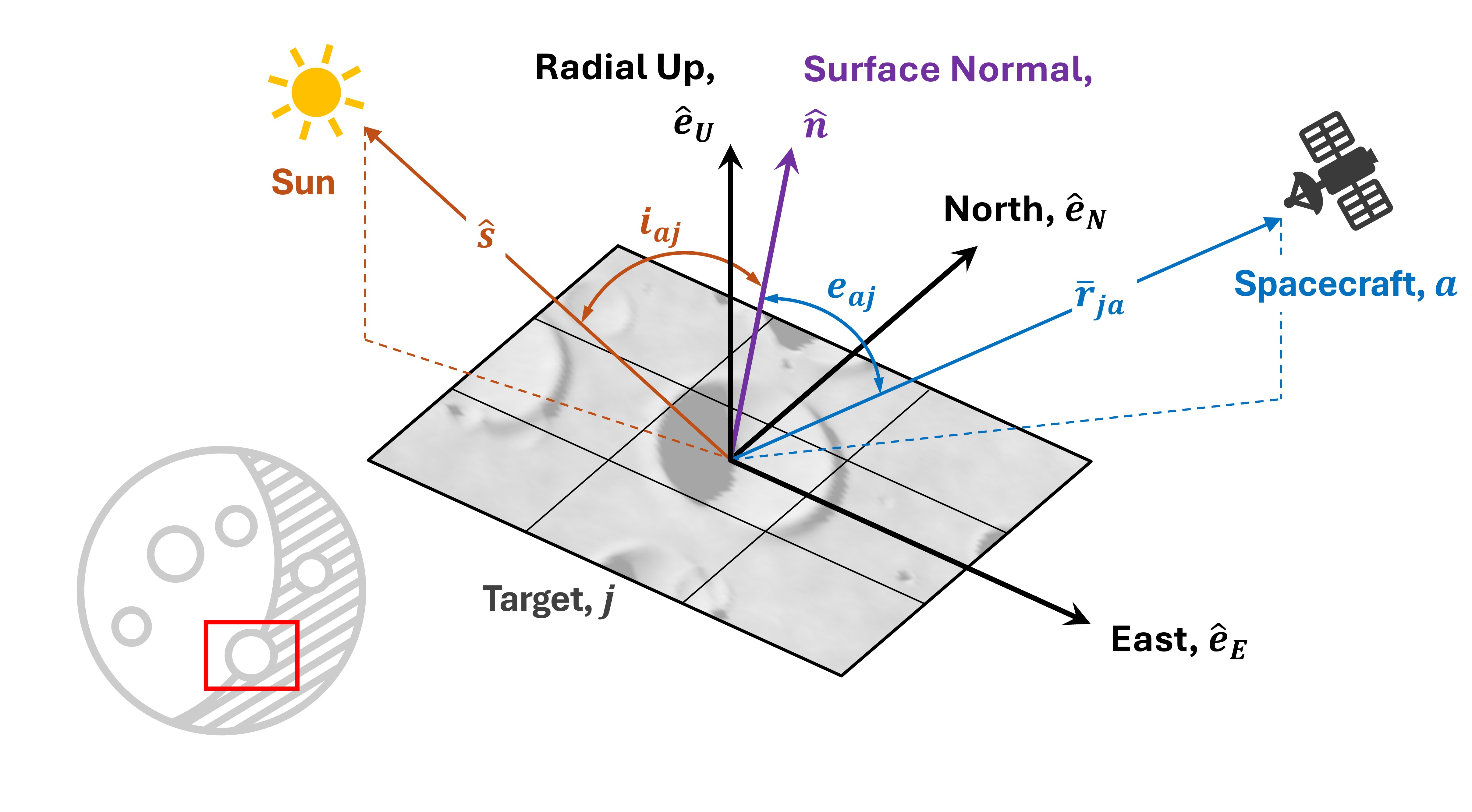}
   \caption{Illustration of the lunar surface observation geometry, showing the relative Sun-target-spacecraft configuration, solar incidence angle, observer emission angle, and local surface orientation.}
    \label{fig:observation_geometry}
   \vspace{0pt}
\end{figure*}

The observation geometry between a spacecraft and a selected lunar surface target is illustrated in Fig.~\ref{fig:observation_geometry}, highlighting the relative Sun-target-spacecraft configuration and the associated illumination and viewing angles.
For a spacecraft $a$, observing a lunar target $j$, the target-to-spacecraft displacement, range, and unit line-of-sight vector are defined as
\begin{equation}
    \begin{aligned}
     \bar r_{ja} (t)
    &=\bar r_{a} (t) - \bar r_{j} (t)\\
    \rho_{ja}(t)
    &=\left\| \bar r_{ja} (t)\right\| \\
    \hat r_{ja} (t)
    &=\frac{\bar r_{ja} (t)}{\rho_{ja}(t)}
\end{aligned}
    \label{eq:observer_direction}
\end{equation}
where $\bar r_{a} (t)$ is the spacecraft
position in the barycentric rotating frame, and $\hat r_{j} (t)$ is the nondimensional target position defined previously. The scalar range is independent of the direction of measurement, such that $\rho_{ja}=\rho_{aj}$. The displacement vector and range are converted from nondimensional units to kilometers by multiplying them by the characteristic length $L^*$, while the unit line-of-sight vector remains unchanged.

The local observation geometry is described by three angles: the solar incidence angle $i_{aj}$, measured between the Sun direction and the outward surface normal;  the observer emission angle $e_{aj}$, measured between the spacecraft line of sight and the surface normal; and the phase angle $\alpha_{aj}$, measured between the target-to-Sun and target-to-spacecraft directions. These angles are obtained from
\begin{equation}
   \begin{aligned}
    \cos i_{aj}
    &=\hat{\bm n}_j \cdot \hat {\bm{s}} \\
    \cos e_{aj}
    &=\hat{\bm n}_j \cdot \hat{r}_{ja} \\
    \cos \alpha_{aj}
    &= \hat{\bm{s}} \cdot \hat{r}_{ja}
\end{aligned} 
\label{eq:angles}
\end{equation}
where $\hat{\bm n}_j$ is the local outward surface normal, $\hat{\bm{s}}$ is the unit direction toward the Sun, and $\hat{\bm r}_{ja}$ is the unit direction from target $j$ toward spacecraft $a$.

To further characterize the observation geometry, 
the solar azimuth angle $\psi_{s,j}$ and observer azimuth angle
$\psi_{a,j}$ are measured clockwise from local north toward east
at target $j$. They are defined as
\begin{equation}
    \begin{aligned}
    \psi_{s,j}
    &=
    \operatorname{atan2}\left(
        \hat{\bm s}\cdot\hat{\bm e}_{E,j} \;, \;
        \hat{\bm s}\cdot\hat{\bm e}_{N,j}
    \right)\\
    \psi_{a,j}
    &=
    \operatorname{atan2}\left(
        \hat{\bm r}_{ja}\cdot\hat{\bm e}_{E,j} \;,\;
        \hat{\bm r}_{ja}\cdot\hat{\bm e}_{N,j}
    \right)
\end{aligned}
    \label{eq:observation_azimuth}
\end{equation}

where $\hat{\bm e}_{E,j}$ and $\hat{\bm e}_{N,j}$
are the local east and north unit vectors defined in Eq.~\eqref{eq:rotated_surface_basis}, respectively.

The observation geometry for spacecraft $a$ and lunar target $j$ is summarized by the six-dimensional vector
\begin{equation}
    \mathfrak g_{aj}(t)=
    \begin{bmatrix}
        \rho_{aj} &
        i_{aj} &
        e_{aj} &
        \alpha_{aj} &
        \psi_{s,j} &
        \psi_{a,j}
    \end{bmatrix}^{T}
    \label{eq:observation_geometry}
\end{equation}
which comprises the target-to-spacecraft range, solar
incidence angle, observer emission angle, Sun-target-observer phase angle, and solar and spacecraft observer azimuth angles, respectively. Together, these quantities characterize the illumination and viewing geometry at each observation time.

\subsection{Observation Criteria}

Not all observation geometries are considered suitable for surface characterization. An observation opportunity is accepted only when the target is illuminated, the spacecraft lies above the local surface horizon, and the prescribed angular and range constraints are satisfied, i.e., 
\begin{equation}
\begin{aligned}
    i_{aj} &\leq 89^\circ \\
    e_{aj} &\leq 85^\circ \\
    \rho_{aj}
    &\leq 200{,}000\ \mathrm{km}
\end{aligned}
\label{eq:observation_criteria}
\end{equation}
where the angular limits ensure positive incidence and emission cosines while excluding near-grazing geometries. The maximum observation range is limited to $200{,}000$ km to restrict the analysis to geometries suitable for lunar imaging and photometric characterization. This threshold is motivated by demonstrated deep-space imaging capabilities. NASA's Lucy spacecraft imaged the Moon with its Lucy Long Range Reconnaissance Imager from approximately $230{,}000$ km at about $1.1$ km/pixel, and from approximately $260{,}000$ km at about $1.3$ km/pixel \cite{NASA_Lucy2022,spencer2024first}. The range limit is a preliminary geometric screening criterion, not an instrument-specific resolution or signal-to-noise requirement. They do not account for local terrain shadowing, surface-feature occlusion, solar or terrestrial eclipses, or spacecraft instrument constraints.

\subsection{Synodic-Resonant Orbits and Candidate Observation Architectures}
\label{sec:synodic_orbits}

The observation geometry developed in the preceding section depends on the relative configuration of the Sun, lunar surface target, and observing spacecraft. Consequently, spacecraft trajectories that provide recurring Sun-Moon-spacecraft configurations are attractive for repeated lunar surface observations. In particular, synodic-resonant orbits offer opportunities to revisit selected surface targets under approximately recurring illumination and viewing conditions \cite{gupta2024cislunar}.

In the Earth-Moon CR3BP, periodic trajectories repeat their position and velocity in the barycentric rotating frame after an orbital period $T_o$. However, the solar direction evolves relative to this frame with the lunar synodic period $T_\odot$. A synodic resonance of $\mathbbmss{p}:\mathbbmss{q}$ denotes a configuration in which the spacecraft completes $\mathbbmss{p}$ orbital revolutions over $\mathbbmss{q}$ lunar synodic cycles. To achieve such a resonance, the spacecraft orbital period $T_o$ must be commensurate with the lunar synodic period $T_\odot$, satisfying
\begin{equation}
    \mathbbmss{p}T_o=\mathbbmss{q}T_\odot
    \label{eq:synodic_resonance}
\end{equation}
where $\mathbbmss{p}$ and $\mathbbmss{q}$ are relatively prime positive integers. The corresponding recurrence period is defined by
\begin{equation}
    T_{\mathrm{rec},o}
    =\mathbbmss{p}T_o=\mathbbmss{q}T_\odot
    \label{eq:synodic_recurrence}
\end{equation}
over which the spacecraft state and prescribed rotating-frame solar longitude repeat. For example, a $2{:}1$ resonance corresponds to two spacecraft revolutions per lunar synodic period, whereas a $3{:}2$ resonance corresponds to three revolutions over two synodic periods.

The changing lunar pole orientation in the rotating frame prevents exact recurrence in general. Nevertheless, synodic resonance motivates approximately recurring observation geometries, such that
\begin{equation}
    \mathfrak g_{aj}(t)
    \approx
    \mathfrak g_{aj}(t+T_{\mathrm{rec},o})
    \label{eq:geometry_recurrence}
\end{equation}
where $\mathfrak g_{aj}$ is the observation geometry vector defined previously. This approximate recurrence is not imposed as an exact constraint on the target geometry.

A variety of periodic-orbit families in the Earth-Moon CR3BP provide potential observation platforms, including planar Lyapunov, three-dimensional halo, butterfly, dragonfly, distant retrograde orbits (DROs), and distant prograde orbits (DPOs). These families exhibit distinct spatial characteristics and, therefore, offer different viewing directions, target ranges, and observation opportunities. Lyapunov and halo orbits provide planar and three-dimensional motion near the collinear libration points, respectively, while butterfly and dragonfly orbits exhibit more complex spatial excursions. DROs and DPOs offer alternative circumlunar viewing geometries as a complementary reference architecture. 

\begin{figure*}[h!]
    \centering
    \includegraphics[width=0.99\linewidth,trim={0cm 0cm 0cm 5.4cm},clip]{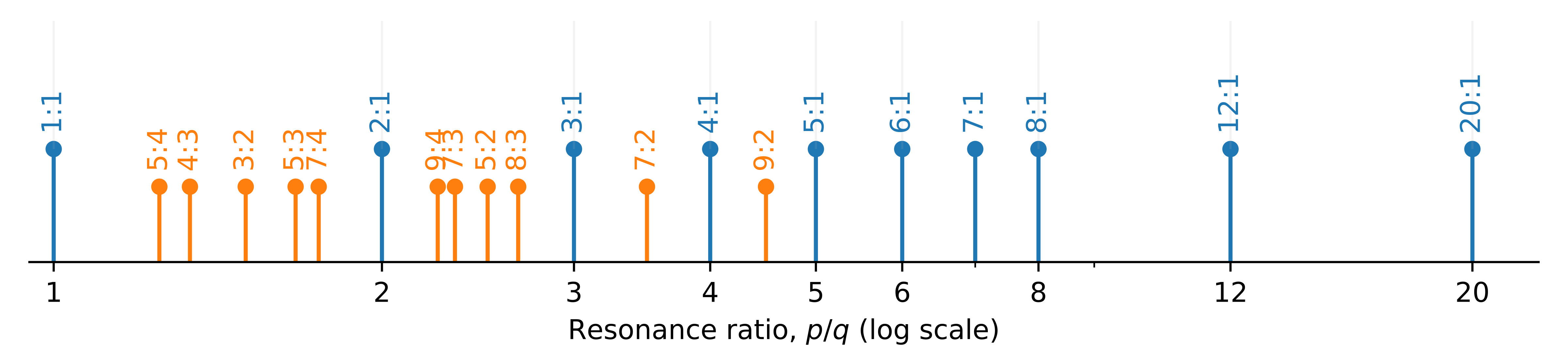}
   \caption{Distribution of the selected synodic resonances $\mathbbmss{p}:\mathbbmss{q}$, satisfying the commensurability condition in Eq.~\eqref{eq:synodic_resonance}.}
    \label{fig:res_values}
   \vspace{0pt}
\end{figure*}

\begin{figure*}[h!]
    \centering
    \includegraphics[width=0.95\linewidth,trim={0cm 0cm 0cm 0cm},clip]{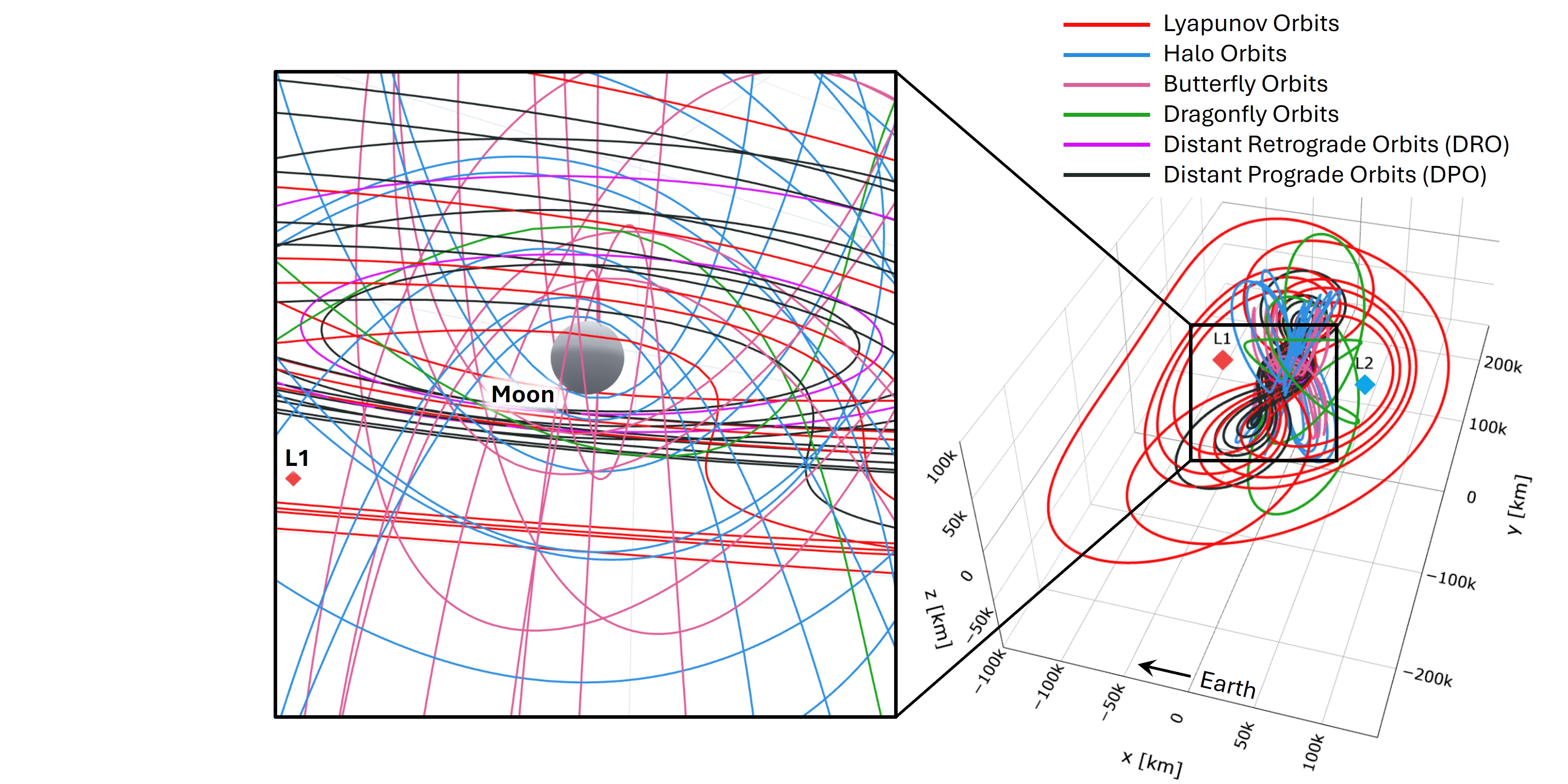}
   \caption{Synodic resonant orbits belonging to the Lyapunov, halo, butterfly, dragonfly, DRO and DPO families, satisfying the selected $\mathbbmss{p}:\mathbbmss{q}$ resonance conditions. Collectively, these orbits constitute the candidate orbit database for the subsequent constellation design and analysis.}
    \label{fig:orbits_syn_res}
   \vspace{0pt}
\end{figure*}

Candidate synodic-resonant trajectories are constructed using periodic solutions from the NASA JPL Three-Body Periodic Orbit Catalog as initial guesses \cite{jpl_periodic_orbits}. The selected solutions are numerically corrected to satisfy the prescribed resonance condition in Eq.~\eqref{eq:synodic_resonance}. Each validated orbit is characterized by its family, resonance ratio, orbital period, and initial state in the Earth-Moon barycentric rotating frame. A representative subset of these orbits, with distinct $\mathbbmss{p}:\mathbbmss{q}$ ratios, is retained in a dedicated catalog to limit the computational cost of constellation design while preserving diversity in orbital geometry, resonance, and stability characteristics. Figure~\ref{fig:res_values} illustrates the distribution of the selected synodic resonance ratios for this study, while Fig.~\ref{fig:orbits_syn_res} presents the corresponding trajectories from the Lyapunov, halo, butterfly, dragonfly, DRO, and DPO orbit families. The resulting catalog defines the candidate trajectories for constellation design.

In addition to orbit selection, the initial position of each spacecraft along its periodic orbit is an important design consideration. Different initial phases along the same orbit produce distinct viewing geometries and observation opportunities over a given time interval. Thus, orbital phasing provides an additional degree of freedom in constellation design without altering the underlying periodic trajectories. The information content of the resulting observation geometries is quantified using the measurement model and Fisher information framework developed in the following sections.

\section{Measurement Model}
\label{sec:measurement_model}

The observation geometry developed in the preceding section establishes the relative illumination and viewing conditions for each lunar surface target. To evaluate the information content of these observations, a measurement model is required that relates the observable quantities to the unknown properties of the lunar surface. For the $j$-th lunar surface target, the local surface state is defined as
\begin{equation}
    \mathbf{x}_j =
    \begin{bmatrix}
        h_j & p_j & q_j & w_j & b_j & c_j
    \end{bmatrix}^{T}
    \label{eq:surface_state}
\end{equation}
where $h_j$ denotes the patch elevation relative to the lunar reference sphere, and $p_j$ and $q_j$ are the local eastward and northward surface gradients, respectively. The remaining parameters $w_j$, $b_j$, and $c_j$ characterize three photometric parameters describing single-scattering albedo and particle phase-function behavior within a Hapke-style reflectance model.

The surface state influences the measurements through two mechanisms. The elevation determines the target position, and the local slopes determine its surface normal, thereby affecting the observation geometry $\mathfrak g_{aj}(t)$. The photometric parameters govern how the surface scatters incident solar radiation toward the observer. The following formulation combines these effects with an additional target-to-spacecraft range measurement.

\subsection{Hapke-Style Reflectance Model}
\label{sec:hapke_model}

The photometric response of the lunar surface is modeled using a simplified form of Hapke's bidirectional reflectance model \cite{hapke1981bidirectional,hapke2012theory}. The model relates the reflected intensity to the solar incidence angle, observer emission angle, Sun-target-observer phase angle, and intrinsic scattering properties of the surface. For spacecraft $a$ observing target $j$, the predicted photometric response is expressed as
\begin{equation}
\mathfrak{R}_{aj} =
\frac{w_j}{4}
\frac{\eta_{i,aj}}{\eta_{i,aj}+\eta_{e,aj}}
\left[
P(\alpha_{aj};b_j,c_j)
 +
H(w_j,\eta_{i,aj})H(w_j,\eta_{e,aj})
-1
\right]
\label{eq:hapke_reflectance}
\end{equation}
where
\begin{equation}
\begin{aligned}
    \eta_{i,aj}&=\cos i_{aj}
    \\
    \eta_{e,aj}&=\cos e_{aj}
\end{aligned}
    \label{eq:hapke_direction_cosines}
\end{equation}
are the solar incidence and observer emission direction cosines, respectively. The parameter $w_j\in(0,1)$ is the single-scattering albedo, representing the probability that a photon interacting with a regolith particle is scattered. A value of $w_j=0$ corresponds to complete absorption with no scattering, whereas $w_j=1$ represents a purely scattering medium with no absorption.

The particle phase function $P(\alpha_{aj};b_j,c_j)$ describes the angular distribution of single-scattered radiation. A two-lobe Henyey-Greenstein representation is adopted as  \cite{hapke2012theory}
\begin{align}
P(\alpha;b,c)
={}&
(1-c)\frac{1-b^2}
{(1+2b\cos\alpha+b^2)^{3/2}}
\nonumber\\
&+
c\frac{1-b^2}
{(1-2b\cos\alpha+b^2)^{3/2}}
\label{eq:particle_phase}
\end{align}
where $b\in[0,1)$ controls the width and angular anisotropy of the scattering lobes, while $c\in[0,1]$ determines the relative contribution of the backward-scattering lobe. In the adopted phase-angle convention, $\alpha=0$ corresponds to the backscattering direction. Based on this convention, the first term with coefficient $1-c$ represents forward scattering, whereas the second term with coefficient $c$ represents backward scattering. 

The influence of the phase-function parameters $b$ and $c$ on the angular distribution of scattered radiation can be understood by examining their limiting and intermediate values. The parameter $b\in[0,1)$ controls the angular concentration of scattering. When $b=0$, scattering is isotropic, meaning that radiation is scattered equally in all directions, and the phase function reduces to $P(\alpha;0,c)=1$, independent of $c$. As $b$ increases toward unity, scattering becomes increasingly concentrated around the forward and backward directions, producing narrower and more pronounced scattering lobes. The limiting value $b=1$ is excluded because the phase function becomes singular in the corresponding scattering directions. 
The parameter $c\in[0,1]$ determines the relative contributions of these two lobes, forward and backward. For $c=0$, only the forward-scattering component is present, favoring scattering toward the direction of incident light ($\alpha=180^\circ$). Conversely, $c=1$ corresponds to purely backward scattering, favoring reflection toward the illumination source ($\alpha=0^\circ$). Intermediate values represent mixtures of forward and backward scattering, with $c=0.5$ assigning equal weights to both components. These details are summarized in Table \ref{tab:scattering}.

\begin{table}[h!]
\centering
\small
\caption{Limiting behavior and physical interpretation of the two-lobe Henyey-Greenstein particle phase-function parameters.}
\label{tab:scattering}
\begin{tabular}{@{}l p{0.6\linewidth}@{}}
\toprule
\textbf{Parameter} & \textbf{Physical interpretation} \\
\midrule
$b=0$ & Isotropic scattering; independent of $c$ \\
$b\to1$ & Strongly directional scattering with increasingly narrow lobes \\
$b=1$ & Excluded; singular in the limiting scattering directions \\
$c=0$ & Forward-scattering component only \\
$c=0.5$ & Equal weighting of forward and backward components \\
$c=1$ & Backward-scattering component only \\
\bottomrule
\end{tabular}
\end{table}

Multiple scattering within the lunar surface material is modeled using Hapke's approximation of the Chandrasekhar $H$-function, i.e., 
\begin{equation}
    H(w,\eta)
    =
    \frac{1+2\eta}
    {1+2\eta\sqrt{1-w}}
    \label{eq:hapke_H}
\end{equation}
where $w$ is the single-scattering albedo and $\eta$ represents either the incidence or emission direction cosine. The Chandrasekhar $H$-function is a radiative-transfer function that accounts for the effects of multiple scattering, wherein photons undergo successive scattering interactions within the surface material before emerging toward the observer. When $w=0$, all incident light is absorbed, resulting in no scattering and $H=1$. As $w$ increases, the scattering probability increases, thereby increasing the contribution of multiple scattering to the reflected radiation. At $w=1$, the material becomes purely scattering with no absorption, and the function reaches its maximum value of $H=1+2\eta$ under the adopted approximation.

The resulting photometric response depends on both the observation geometry and the unknown surface properties. The local gradients $p_j$ and $q_j$ modify the surface normal, thereby influencing the incidence and emission angles. In particular, the solar and observer azimuths determine the directions of illumination and viewing relative to these gradients, affecting the sensitivity of the photometric response to the eastward and northward slopes. The parameters $w_j$, $b_j$, and $c_j$, on the other hand, govern the intrinsic scattering characteristics of the surface. 
The observable $\mathfrak{R}_{aj}$ is treated as a dimensionless radiance factor. Opposition surge, unresolved macroscopic roughness, and radiometric calibration of the received flux are outside the scope of this study. The model is evaluated only for observation opportunities satisfying the illumination and viewing criteria defined previously.

\subsection{Combined Range and Photometric Measurements}
\label{sec:combined_measurements}

Although photometric measurements provide information about surface orientation and scattering properties, ambiguities may arise between changes in local topography and material reflectance. To improve the characterization of the surface state, an additional target-to-spacecraft range measurement is considered \cite{grumpe2014construction}. For spacecraft $a$ observing target $j$ at time $t_k$, the predicted dimensional range (in km) is
\begin{equation}
    \rho_{ajk}(\mathbf{x}_j)
    =
    L^* \left\|
    \bar{r}_a(t_k)
    -
    \bar{r}_j(t_k;\mathbf{x}_j)
    \right\|
    \label{eq:range_measurement}
\end{equation}
where $\bar{r}_a$ and $\bar{r}_j$ are the nondimensional spacecraft and target position vectors expressed in the rotating frame $\mathcal{R}$, respectively, and the target  position depends on its elevation $h_j$ through Eq.~\eqref{eq:targetposition}. The range measurement is introduced as a hypothetical complementary channel, assumed statistically independent of the photometric measurement.

The combined measurement model is written as
\begin{equation}
    \mathbf{y}_{ajk}
    =
    \mathbf{m}_{ajk}(\mathbf{x}_j)
    +
    \boldsymbol{\nu}_{ajk}
    \label{eq:combined_measurement}
\end{equation}
where the predicted measurement vector is
\begin{equation}
    \mathbf{m}_{ajk}(\mathbf{x}_j)
    =
    \begin{bmatrix}
        \rho_{ajk}(\mathbf{x}_j) \\ 
        \mathfrak{R}_{ajk}(\mathbf{x}_j)
    \end{bmatrix}
    \label{eq:measurement_function}
\end{equation}
and $\boldsymbol{\nu}_{ajk}$ represents the
measurement noise. The measurement errors are modeled as independent, zero-mean Gaussian random variables:
\begin{equation}
    \boldsymbol{\nu}_{ajk}
    \sim
    \mathcal{N}(\mathbf{0},\mathbf{R}),
    \qquad
    \mathbf{R}
    =
    \begin{bmatrix}
        \sigma_\rho^2& 0\\
        0 & \sigma_{\mathfrak R}^2 
    \end{bmatrix}
    \label{eq:measurement_covariance}
\end{equation}
where $\sigma_\rho$ and $\sigma_{\mathfrak R}$ are the assumed standard deviations of the range and photometric measurements, respectively. For the numerical analysis, these are taken as $\sigma_\rho=0.1$ km and $\sigma_{\mathfrak R}=0.01$. The assumed $100$ m range standard deviation is an idealized numerical input, not a demonstrated ranging capability for an uncooperative lunar surface patch at the observation distances considered.

The two measurement components provide complementary information about the surface state. Range is directly sensitive to the patch elevation $h_j$, whereas the photometric response depends on the local slopes, scattering parameters, and illumination geometry. Consequently, their combination can reduce ambiguities between the topographic and photometric parameters, providing a more informative measurement model for lunar surface characterization.

Both measurements are considered available only when the corresponding observation geometry satisfies the prescribed acceptance criteria. The assumed noise levels are constant across accepted observations and do not explicitly account for variations in instrument performance with range, illumination, or exposure time.

\section{Fisher Information}
\label{sec:fisher_information}

The Fisher information matrix (FIM) \cite{pukelsheim2006optimal} provides a quantitative measure of the sensitivity of  observations to the unknown surface parameters. For the measurement model in Eq.~\eqref{eq:combined_measurement}, the local measurement sensitivity matrix is defined as
\begin{equation}
    \mathbf{H}_{ajk}
    =
    \left.
    \frac{\partial
    \mathbf{m}_{ajk}(\mathbf{x}_j)}
    {\partial\mathbf{x}_j}
    \right|_{\mathbf{x}_j=\mathbf{x}_{j,0}}
    =
    \begin{bmatrix}
    \displaystyle
    \frac{\partial\rho_{ajk}}{\partial\mathbf{x}_j}
    \\[3mm]
    \displaystyle
    \frac{\partial\mathfrak{R}_{ajk}}{\partial\mathbf{x}_j}
    \end{bmatrix}_{\mathbf{x}_j=\mathbf{x}_{j,0}}
    \label{eq:measurement_jacobian}
\end{equation}
where $\mathbf{x}_{j,0}$ denotes the nominal surface state about which the measurement model is linearized. The matrix $\mathbf{H}_{ajk}\in\mathbb{R}^{2\times6}$ describes how changes in the six surface parameters affect the range and photometric measurements. The nominal surface state is chosen as 
\begin{equation}
    \mathbf{x}_{j,0}=
    \begin{bmatrix}
    0 & 0 & 0 & 0.55 & 0.25 & 0.15
    \end{bmatrix}^T
\end{equation} 
with zero reference elevation and surface gradients. The photometric parameters are selected as illustrative nominal values, with the single-scattering albedo and phase-function width consistent with published lunar regolith measurements \cite{gu2025photometric,sato2014resolved}.

Assuming statistically independent observations, the Fisher information $\mathbf{F}_j^{\mathbf x}$ accumulated for target $j$ from a constellation of $N_s$ spacecraft is
\begin{equation}
    \mathbf{F}_j^{\mathbf x}
    =
    \sum_{a=1}^{N_s}
    \sum_{k\in\mathcal{V}_{aj}}
    \mathbf{H}_{ajk}^{T}
    \mathbf{R}^{-1}
    \mathbf{H}_{ajk}
    \label{eq:fisher_information_raw}
\end{equation}
where $\mathcal{V}_{aj}$ denotes the set of observation times at which spacecraft $a$ satisfies the acceptance criteria for target $j$. Each accepted observation contributes information according to its measurement sensitivity and noise covariance.

The two measurement channels contribute differently to the information matrix. The range measurements directly constrain the elevation, while the photometric measurements provide sensitivity to the surface slopes and scattering parameters. For the adopted surface-position model, differentiating Eq.~\eqref{eq:range_measurement} with respect to $h_j$ using the target-position relation in Eq.~\eqref{eq:targetposition} yields
\begin{equation}
    \left.{\frac{\partial\rho_{aj}}{\partial h_j} }\right|_{t_k} 
    = 
    -\hat{\bm r}_{ja}(t_k) \; \cdot \; \hat{\bm e}_{U,j}^{\mathcal{R}} (t_k)
    \label{eq:range_sensitivity}
\end{equation}
which expresses the range sensitivity to surface elevation in terms of the projection of the line-of-sight direction onto the local radial direction, evaluated at observation $k$. In contrast, 
\begin{equation}
    \frac{\partial\rho_{aj}}
    {\partial(p_j,q_j,w_j,b_j,c_j)}
    =\mathbf{0}^{T}
\end{equation}
thus indicating that the range measurement is independent of the surface gradients and photometric parameters. When combined with photometric measurements, this direct elevation sensitivity can reduce ambiguities in joint estimation. The photometric response, however, depends on all six parameters, with elevation affecting it indirectly through the viewing geometry. Due to the nonlinear dependence of reflectance on these parameters, the corresponding partial derivatives are evaluated numerically using central finite differences.

Since the surface state contains parameters with different physical units and numerical magnitudes, the Fisher information matrix is normalized before comparing observation architectures. A dimensionless parameter vector $\mathbf{u}_j$ is introduced through
\begin{equation}
    \mathbf{x}_j
    =
    \mathbf{x}_{j,0}
    +
    \mathbf{S}\mathbf{u}_j
    \label{eq:state_normalization}
\end{equation}
where $\mathbf{S}$ is a diagonal matrix containing characteristic scalings for the six state parameters. For the numerical analysis, the scaling matrix is chosen as
\begin{equation}
    \mathbf{S}
    =
    \operatorname{diag}
    \left(
    0.1\,\mathrm{km},
    0.1,\,
    0.1,\,
    0.2,\,
    0.2,\,
    0.2
    \right)
    \label{eq:parameter_scales}
\end{equation}
where these scales define the relative importance of perturbations in the different surface parameters and are not interpreted as prior uncertainties.

The normalized Fisher information matrix for a lunar target $j$ is therefore
\begin{equation}
    \mathbf{F}_j
    =
    \sum_{a=1}^{N_s}
    \sum_{k\in\mathcal{V}_{aj}}
    (\mathbf{H}_{ajk}\mathbf{S})^{T}
    \mathbf{R}^{-1}
    (\mathbf{H}_{ajk}\mathbf{S})
    \label{eq:fisher_information_normalized}
\end{equation}
which accumulates the information contributed by all valid measurements acquired by the constellation spacecraft at different observation times. For $N_t$ lunar surface targets, assuming independent target states and measurement errors, the collective Fisher information matrix takes the block-diagonal form
\begin{equation}
    \mathbf{F}
    =
    \operatorname{blkdiag}
    \left(
        \mathbf{F}_1,
        \mathbf{F}_2,
        \ldots,
        \mathbf{F}_{N_t}
    \right)
    \label{eq:collective_fisher}
\end{equation}
where each block represents the information accumulated for the six parameters associated with a particular lunar surface target.

\subsection{E-optimality criterion}
To evaluate the ability of a constellation to constrain all surface parameters, the E-optimality criterion is adopted. For target $j$, the corresponding information metric is defined as
\begin{equation}
    J_{E,j}
    =
    \lambda_{\min}(\mathbf{F}_j)
    \label{eq:eoptimal_target}
\end{equation}
where $\lambda_{\min}$ denotes the smallest eigenvalue of the normalized Fisher information matrix. This eigenvalue characterizes the weakest observable combination of the surface parameters.

For a constellation designed to observe multiple lunar targets, the overall E-optimality metric is defined as
\begin{equation}
    J_E
    =
    \lambda_{\min}(\mathbf{F})
    =
    \min_{j=1,\ldots,N_t}
    \lambda_{\min}(\mathbf{F}_j)
    \label{eq:eoptimal_global}
\end{equation}
and, therefore, maximizing $J_E$ improves the weakest information direction across all selected targets, preventing highly informative observations of one target from compensating for poor observability at another.

When the normalized Fisher information matrix is nonsingular, the Cram\'er-Rao lower bound provides a theoretical limit on the covariance of an unbiased estimate of the surface state, given by 
\begin{equation}
    \operatorname{Cov}(\hat{\mathbf{x}}_j)
    \succeq
    \mathbf{S}\mathbf{F}_j^{-1}\mathbf{S}^{T}
    \label{eq:cramer_rao}
\end{equation}
and the square roots of the diagonal elements of $\mathbf{S}\mathbf{F}_j^{-1}\mathbf{S}^{T}$ represent the theoretical lower bounds on the marginal $1\sigma$ uncertainties of the individual surface-state parameters. Thus, the Fisher information matrix provides a connection between the observation geometry, measurement sensitivity, and achievable estimation precision under the adopted statistical assumptions.

\section{Constellation Optimization}
\label{sec:constellation_optimization}

The constellation design problem seeks to identify a combination of spacecraft trajectories and initial orbital phases that maximizes the information available for  estimating lunar surface properties. The design space consists of a finite set of synodic-resonant periodic orbits, with each orbit evaluated at different initial phases. The resulting problem is combinatorial, as the performance of a constellation depends on the collective observation geometries provided by the selected spacecraft.

\subsection{Design Space and Optimization Objective}
\label{sec:optimization_objective}

The candidate orbit catalog contains 101 synodic-resonant periodic orbits selected from the families discussed previously in Section~\ref{sec:synodic_orbits}. Each orbit is evaluated at 100 equally spaced initial phases, ranging from 0 to 0.99 in increments of 0.01 of the orbital period. Consequently, the total number of candidate spacecraft placements is
\begin{equation}
    M = 101\times100 = 10{,}100
    \label{eq:candidate_placements}
\end{equation}
such that, each candidate represents a unique combination of a periodic orbit and its initial phase. Multiple spacecraft may be permitted to occupy the same periodic orbit, provided that their initial phases are distinct. This flexibility allows the optimization to investigate whether appropriately phased spacecraft on the same trajectory provide complementary observations.

For a constellation containing $N_s$ spacecraft, the number of possible configurations is
\begin{equation}
    N_{\mathrm{comb}}
    =
    \binom{M}{N_s}
    =
    \frac{M!}{N_s!(M-N_s)!}
    \label{eq:constellation_combinations}
\end{equation}
where, if $N_s=3$ the resulting $N_{\mathrm{comb}}\approx 1.72\times10^{11}$ and if $N_s=4$ the resulting $N_{\mathrm{comb}}\approx 4.33\times10^{14}$.  Exhaustive evaluation of this design space would be computationally expensive, particularly because each candidate constellation requires the accumulation of information over multiple targets and observation times.

The optimization objective is based on the E-optimality criterion introduced in the preceding section. Let $\mathcal{A}$ denote a selected constellation of $N_s$ orbit-phase placements. The objective is to maximize $J_E(\mathcal{A})$, or equivalently, minimize its negative value:
\begin{equation}
\max_{\mathcal{A}} J_E(\mathcal{A})
    \quad \Longleftrightarrow \quad
    \min_{\mathcal{A}} \left[-J_E(\mathcal{A})\right]
    \label{eq:constellation_objective}
\end{equation} thereby improving the weakest observable parameter direction of the least-informed lunar target. This criterion favors constellations whose measurement sensitivities cover all selected targets, and penalizes those that concentrate information on a few well-observed sites.

\subsection{Optimization Algorithm}
\label{sec:optimization_algorithm}

Given the large combinatorial design space, a randomized multistart greedy-and-exchange heuristic is employed, following the general principles of multistart optimization and greedy randomized adaptive search procedures \cite{marti2013multi,feo1995greedy}. An initial constellation is constructed using a greedy procedure, in which spacecraft placements are added sequentially based on their contribution to the optimization objective. Additional search starts are initialized using randomly selected complete constellations, allowing the search to explore different regions of the design space. 

Each initial constellation is subsequently improved through single-spacecraft exchanges. During an exchange, one selected orbit-phase placement is replaced by an alternative candidate, and the resulting constellation is evaluated. The best improving replacement is accepted, and the process continues until no further improvement is identified within the explored neighborhood or the specified search limits are reached. For a constellation of $N_s$ spacecraft, a complete single-exchange neighborhood contains up to
\begin{equation}
    N_{\mathrm{exchange}}
    =
    N_s(M-N_s)
    \label{eq:exchange_neighborhood}
\end{equation}
where $M$ is the total number of candidate orbit-phase placements and $N_s$ is the number of spacecraft.
For example, $M=10{,}100$ and $N_s=3$, resulting in up to $30{,}291$ possible single-spacecraft replacements per exchange iteration. The 25 highest-ranked architectures encountered during the search are retained for each constellation size. The prescribed computational budget permits up to $2\times10^6$ candidate evaluations, with approximately $50{,}000$ randomized restarts and up to $40$ exchange iterations per restart. The randomized restarts facilitate exploration of different regions of the combinatorial design space, while the exchange procedure locally refines the candidate architectures through modifications to individual orbit and phase selections.

Unlike exhaustive enumeration, this approach explores only a subset of the complete design space. Consequently, the selected constellation is the best solution found by the search, and global optimality is not guaranteed.

\subsection{Observation Horizon and Assumptions}
\label{sec:optimization_observations}

All candidate constellations are evaluated over a common observation horizon spanning two lunar synodic periods,
\begin{equation}
    T_{\mathrm{obs}}
    =
    2T_\odot
    \approx 59.06\ \mathrm{days}
    \label{eq:optimization_horizon}
\end{equation}
over which the spacecraft trajectories and observation geometries are sampled at one-hour intervals. At each observation epoch, the illumination, viewing, and range criteria established previously are evaluated for every spacecraft-target pair. When an observation satisfies these criteria, its corresponding measurement sensitivity contributes to the accumulated Fisher information matrix of the target. The information obtained from different spacecraft and observation times is combined under the assumption of statistically independent measurement errors. At this stage, the analysis does not impose sensor-tasking or observation-scheduling constraints. Each spacecraft is assumed capable of acquiring measurements of multiple eligible lunar targets at the same observation epoch. Consequently, the accumulated information represents potential measurement capability rather than an operational acquisition schedule.

\section{Results and Significance}
\label{sec:results_significance}

The information-based constellation optimization is evaluated for the selected lunar surface targets over an observation horizon of 59.06 days. The analysis examines the optimization convergence, selected spacecraft trajectories, accumulation of Fisher information, observation opportunities, and theoretical estimation uncertainty. Together, these results illustrate how the selection of resonant orbits and spacecraft phasing influences the information available for lunar surface characterization.

\subsection{Optimization Convergence and Selected Constellations}
\label{sec:optimization_results}

\begin{figure*}[h!]
    \centering
    \includegraphics[width=0.95\linewidth,trim={0cm 0cm 0cm 0cm},clip]{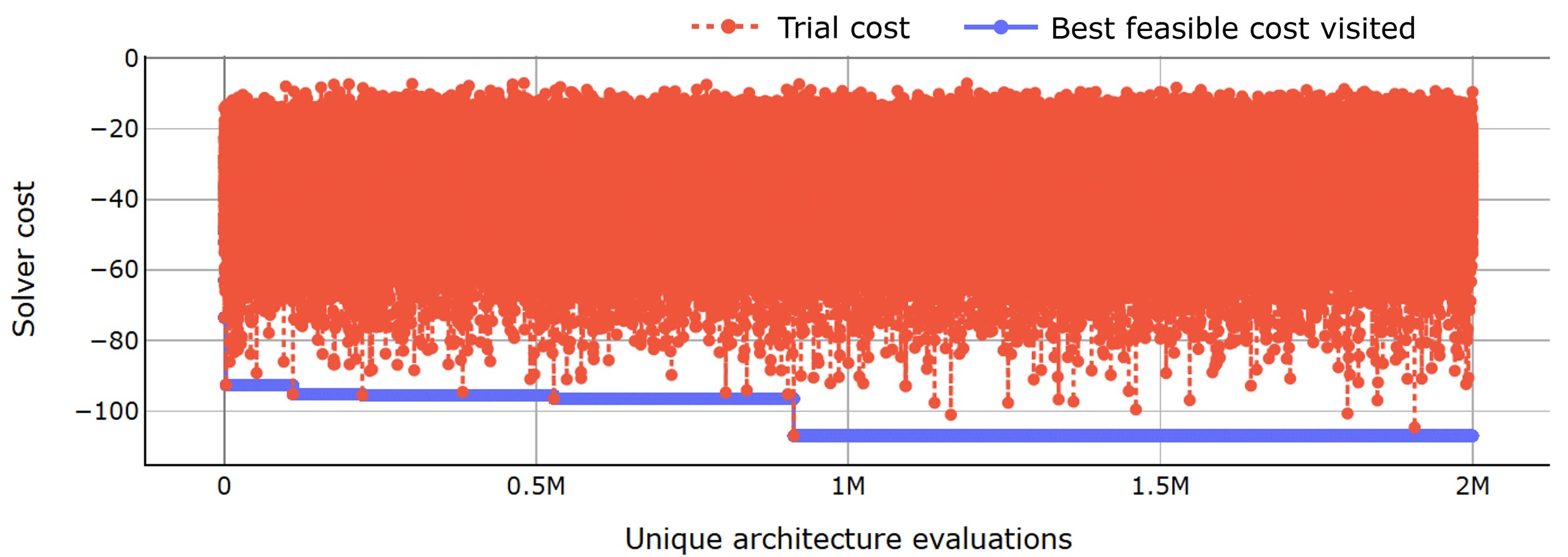}
   \caption{Convergence history of the greedy search optimization algorithm for a five-spacecraft constellation, showing the best (minimum) objective function, $-J_E$, achieved over $2\times10^6$ evaluated constellation configurations. }
    \label{fig:sc5_same_orb_phase_greedy_convergence}
   \vspace{0pt}
\end{figure*}

The convergence history of the multistart greedy-and-exchange algorithm for a five-spacecraft constellation is presented in  Fig.~\ref{fig:sc5_same_orb_phase_greedy_convergence}. Similar convergence behavior is observed for the other constellation sizes. The figure  tracks the lowest objective function value, $-J_E$, attained as the search progresses through successive evaluations of candidate constellation architectures. The progressive reduction in the objective function reflects the improvements achieved through the combined greedy construction, randomized initialization, and local exchange procedures.

\begin{figure*}[h!]
    \centering
    \begin{subfigure}{0.99\linewidth}
        \centering
        \includegraphics[width=\linewidth,trim={0cm 0cm 0cm 0cm},clip]{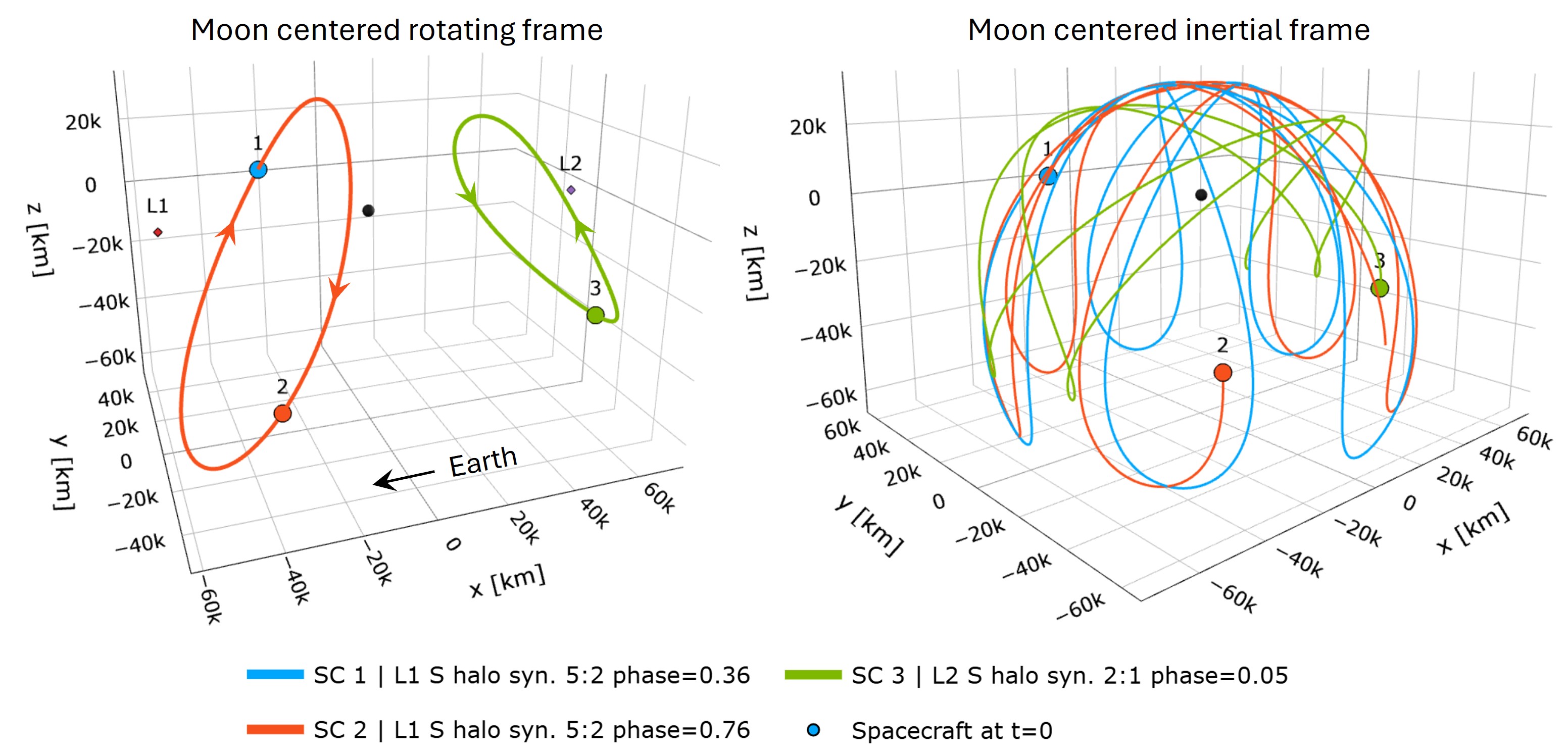}
        \caption{Three-spacecraft configuration.}
        \label{fig:sc3_same_orb_phase_greedy_orbit_config}
    \end{subfigure}

    \vspace{0.3cm}

    \begin{subfigure}{0.99\linewidth}
        \centering
        \includegraphics[width=\linewidth,trim={0cm 0cm 0cm 0cm},clip]{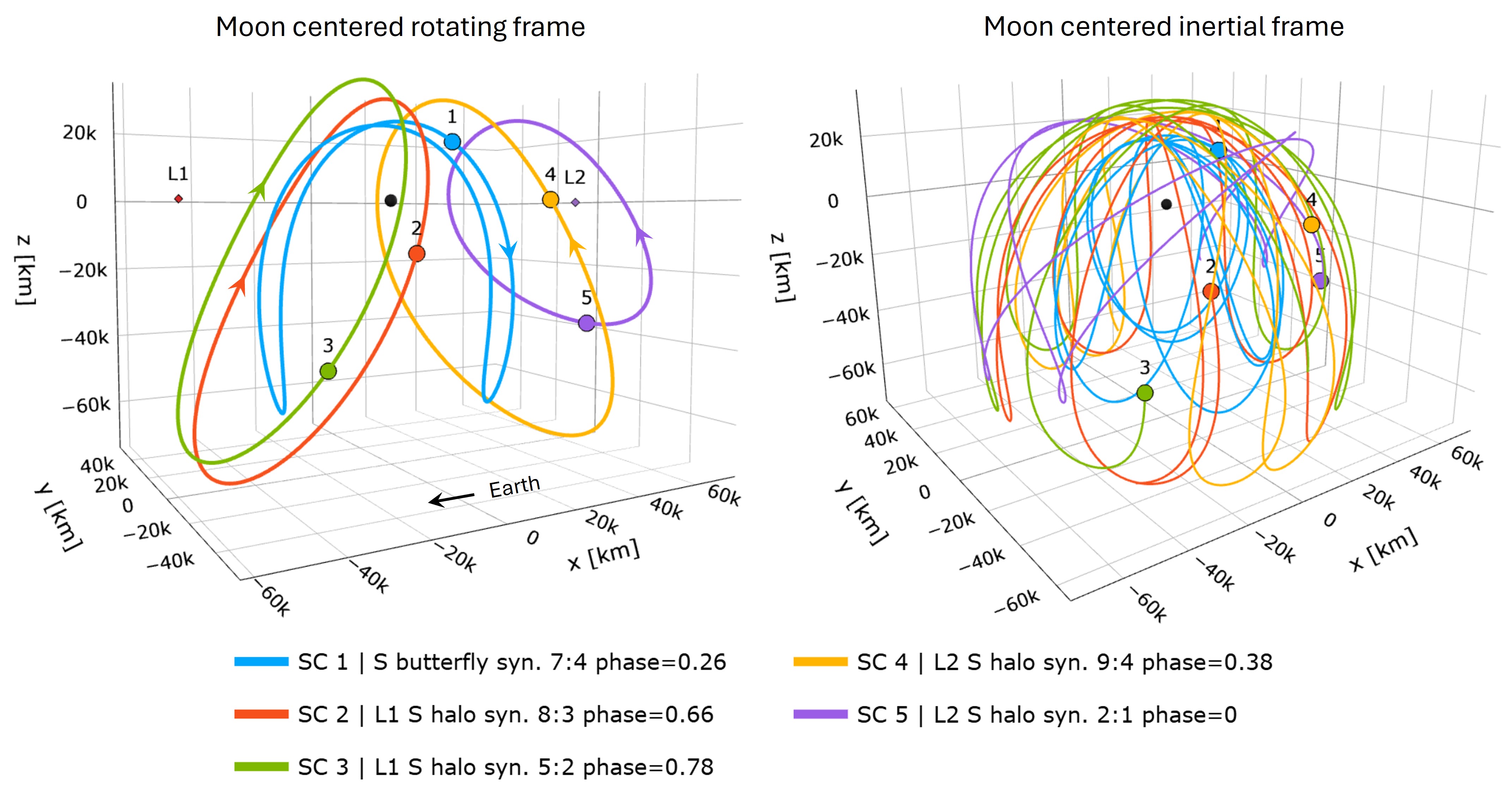}
        \caption{Five-spacecraft configuration.}
        \label{fig:sc5_same_orb_phase_greedy_orbit_config}
    \end{subfigure}

    \caption{Highest-ranked constellation trajectories in the Moon-centered rotating frame (left) and Moon-centered inertial frame (right) for the three- and five-spacecraft cases, with markers indicating the initial spacecraft positions along their respective orbits. }
    \label{fig:same_orb_phase_greedy_orbit_config}
    \vspace{0pt}
\end{figure*}

The highest-ranked three- and five-spacecraft constellation architectures are illustrated in Figs.~\ref{fig:sc3_same_orb_phase_greedy_orbit_config} and \ref{fig:sc5_same_orb_phase_greedy_orbit_config}, respectively. All initial phase values are expressed as fractions of the corresponding orbital periods. For halo orbits, the zero-phase reference is defined at the $xz$-plane crossing corresponding to apoapsis, whereas for butterfly orbits, it is defined at the $xz$-plane crossing closer to the Earth.  

For the three-spacecraft configuration, two spacecraft occupy the same southern $L_1$ halo orbit with a $5{:}2$ synodic resonance, at initial phases of $0.36$ and $0.76$, respectively. The third spacecraft occupies an $L_2$ halo orbit with a $2{:}1$ synodic resonance, at an initial phase of $0.05$.

For the five-spacecraft configuration, one spacecraft occupies a southern butterfly orbit with a $7{:}4$ synodic resonance, at an initial phase of $0.26$. Two spacecraft occupy distinct southern $L_1$ halo orbits with $8{:}3$ and $5{:}2$ synodic resonances, at initial phases  of $0.66$ and $0.78$, respectively. The remaining two spacecraft occupy southern $L_2$ halo orbits with $9{:}4$ and $2{:}1$ synodic resonances, at initial phases of $0.38$ and $0$, respectively.

\subsection{Fisher Information Accumulation and Eigenvalue Analysis}
\label{sec:information_results}

\subsubsection{Temporal Evolution of E-Optimality}

\begin{figure*}[h!]
    \centering
    \begin{subfigure}{0.99\linewidth}
        \centering
        \includegraphics[width=\linewidth,trim={0cm 0cm 0cm 0cm},clip]{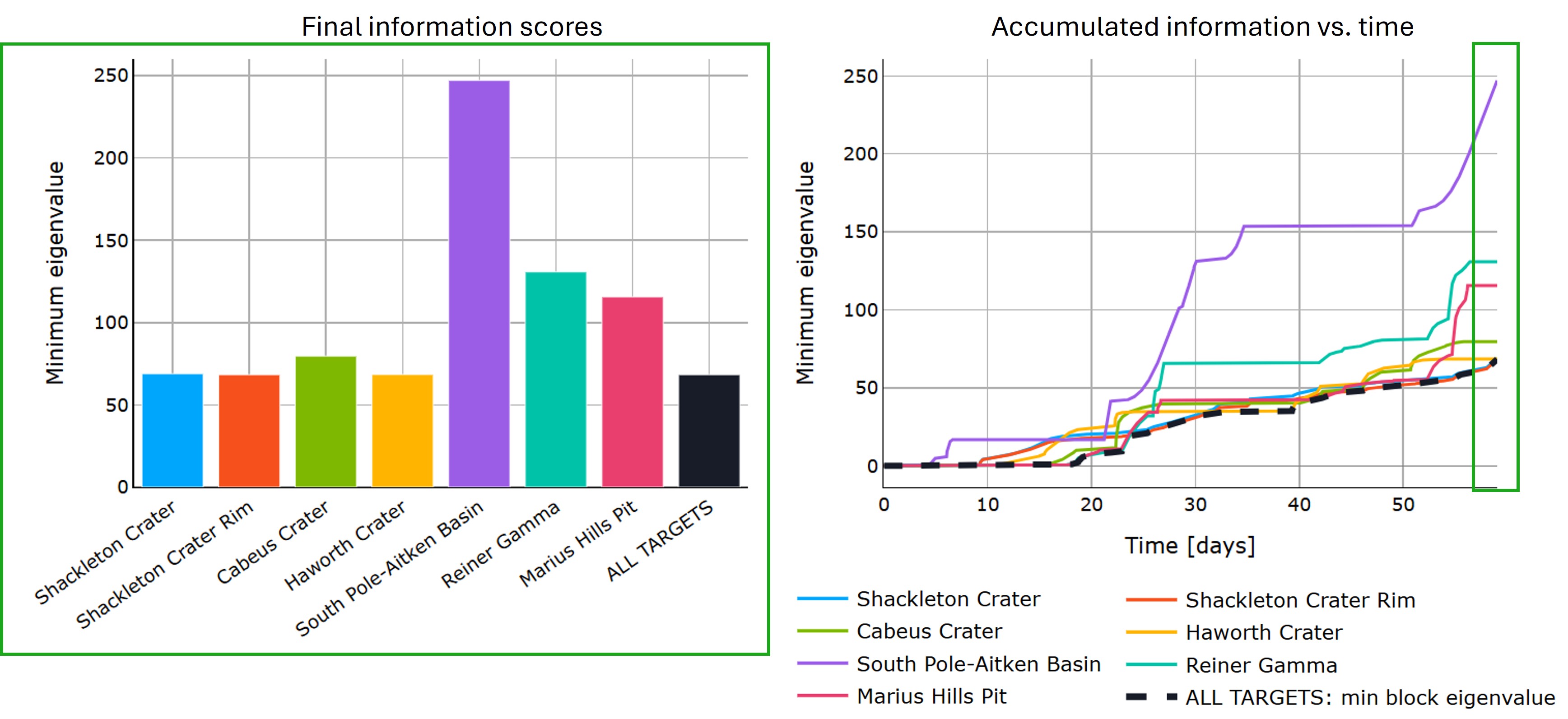}
        \caption{Three-spacecraft configuration.}
        \label{fig:sc3_same_orb_phase_greedy_orbit_e-optimal}
    \end{subfigure}

    \vspace{0.3cm}

    \begin{subfigure}{0.99\linewidth}
        \centering
        \includegraphics[width=\linewidth,trim={0cm 0cm 0cm 0cm},clip]{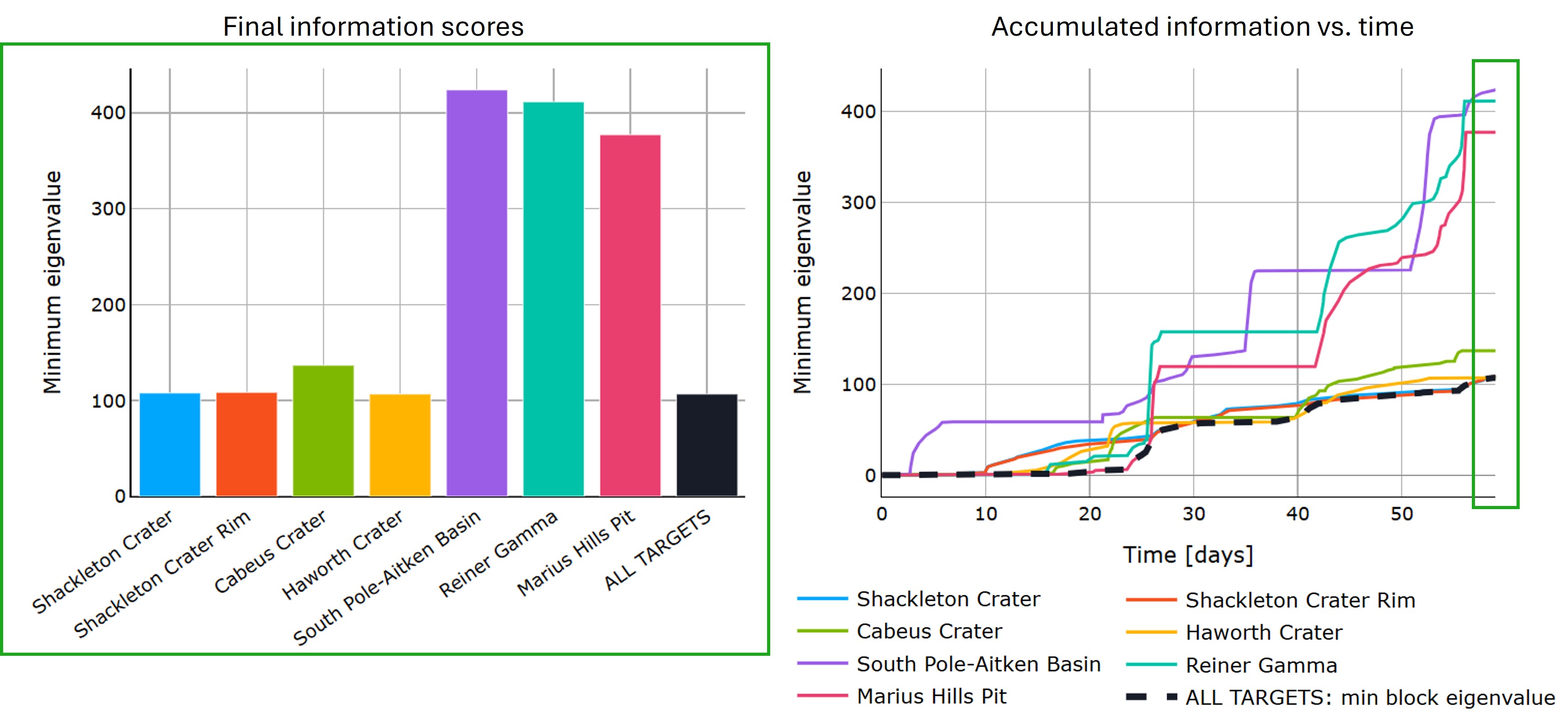}
        \caption{Five-spacecraft configuration.}
        \label{fig:sc5_same_orb_phase_greedy_orbit_e-optimal}
    \end{subfigure}

    \caption{E-optimality analysis of the optimized three- and five-spacecraft     constellations over two lunar synodic cycles ($\approx59$ days). For each configuration, the left panel shows the minimum eigenvalue of the Fisher information matrix for each lunar target and the overall constellation E-optimality at the end of the measurement horizon,   while the right panel illustrates their cumulative evolution as observations are acquired over time.}
    \label{fig:same_orb_phase_greedy_orbit_e-optimal}
    \vspace{0pt}
\end{figure*}

The E-optimality characteristics of the selected constellations are presented in Figs.~\ref{fig:sc3_same_orb_phase_greedy_orbit_e-optimal} and \ref{fig:sc5_same_orb_phase_greedy_orbit_e-optimal} for the three- and five-spacecraft constellations, respectively. The five-spacecraft configuration achieves greater overall information accumulation than the three-spacecraft configuration, although the improvement varies across individual lunar surface targets.

The temporal evolution of the minimum eigenvalues reveals distinct information accumulation patterns across the selected targets. Since statistically independent measurements contribute positive semidefinite  information, the accumulated Fisher information is non-decreasing in the positive-semidefinite ordering. Consequently, the minimum eigenvalue associated with each target cannot decrease as additional valid measurements are incorporated. The rate of information accumulation, however, depends on both the availability and geometric diversity of the observations. Measurements obtained from similar illumination and viewing directions may primarily reinforce previously constrained parameter combinations, whereas observations with complementary sensitivities can improve the weakest information directions.

In both configurations, targets located at relatively lower absolute latitudes, such as the selected location within the South Pole- Basin, Reiner Gamma, and Marius Hills Pit, exhibit greater information accumulation. In contrast, targets in the vicinity of the  lunar south pole, including Shackleton Crater and its rim, Cabeus Crater, and Haworth Crater, exhibit relatively low minimum eigenvalues throughout the observation horizon.

\subsubsection{Eigenvalue Spectra and Observation Statistics}

\begin{figure*}[h!]
    \centering
    \begin{subfigure}{0.99\linewidth}
        \centering
        \includegraphics[width=\linewidth,trim={0cm 0cm 0cm 0cm},clip]{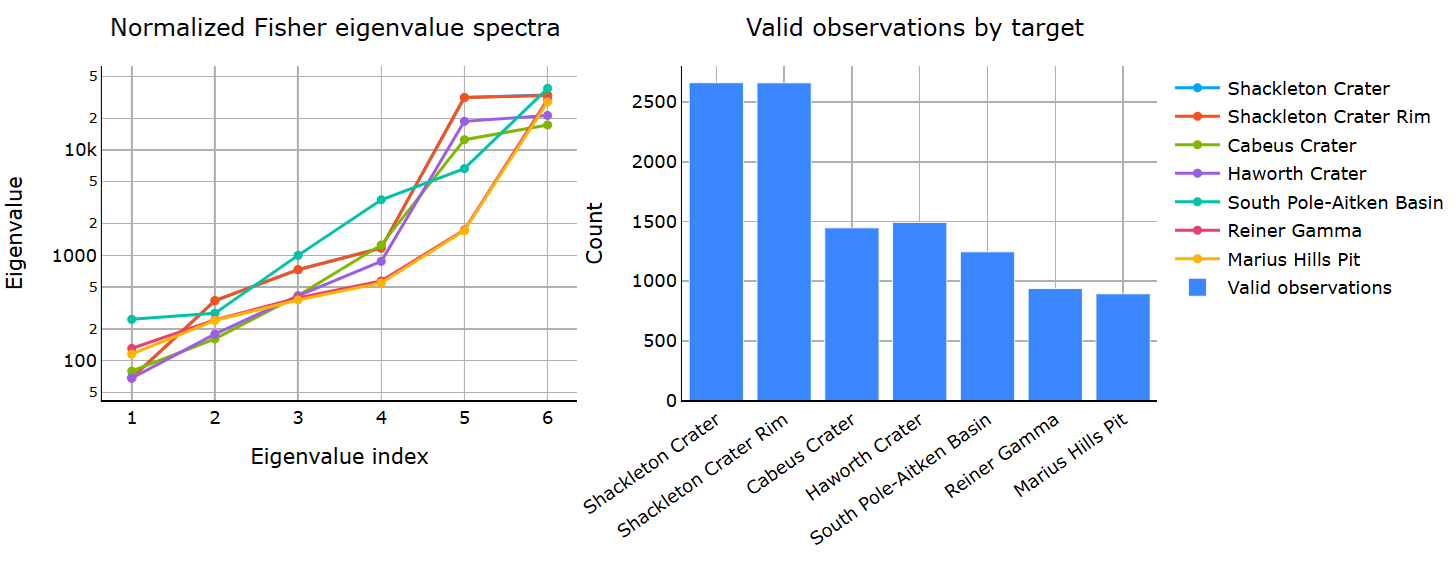}
        \caption{Three-spacecraft configuration.}
        \label{fig:sc3_same_orb_phase_greedy_orbit_info-diagnostics}
    \end{subfigure}

    \vspace{0.3cm}

    \begin{subfigure}{0.99\linewidth}
        \centering
        \includegraphics[width=\linewidth,trim={0cm 0cm 0cm 0cm},clip]{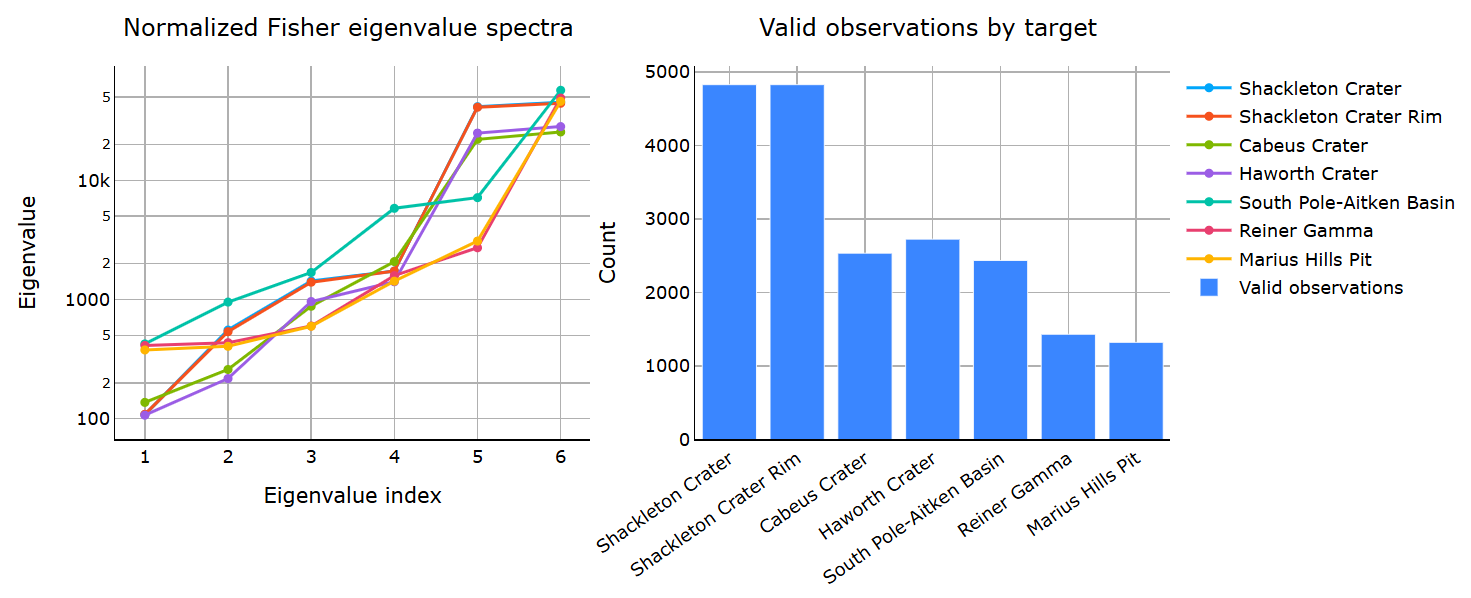}
        \caption{Five-spacecraft configuration.}
        \label{fig:sc5_same_orb_phase_greedy_orbit_info-diagnostics}
    \end{subfigure}

    \caption{Information characteristics of the optimized three- and five-spacecraft constellations at the end of the observation horizon spanning two lunar synodic cycles ($\approx59$ days). For each configuration, the left panel shows the complete eigenvalue spectra of the Fisher information matrices for individual lunar surface targets, while the right panel presents the total number of accepted observations for each target.}
    \label{fig:same_orb_phase_greedy_orbit_info-diagnostics}
    \vspace{0pt}
\end{figure*}

A broader assessment of the information characteristics of the selected three- and five-spacecraft constellations is provided in Fig.~\ref{fig:same_orb_phase_greedy_orbit_info-diagnostics}, which presents the eigenvalue spectra of the normalized Fisher information matrices for individual lunar targets. Unlike the E-optimality criterion, which considers only the minimum eigenvalue, the complete eigenvalue spectrum reveals how information is distributed among different combinations of surface-state parameters. The corresponding minimum eigenvalues at the end of the observation horizon are presented in Fig.~\ref{fig:same_orb_phase_greedy_orbit_e-optimal}.

For the three-spacecraft configuration, Shackleton Crater Rim exhibits the lowest minimum eigenvalue of $68.37$, despite accumulating $2662$ valid observations. Haworth Crater achieves a comparable value of $68.47$ with only $1492$ observations, while Shackleton Crater achieves a slightly higher value of $68.98$ from $2663$ observations. Consequently, Shackleton Crater Rim governs the overall constellation E-optimality score of $J_E=68.37$. In contrast, the representative target within the South Pole-Aitken Basin achieves a minimum eigenvalue of $247.06$ with only $1246$ observations, about $3.6$ times that of Shackleton Crater Rim with less than half as many observations.

Similar trends are observed for the five-spacecraft configuration, although the accumulated information is considerably greater. Haworth Crater attains a minimum eigenvalue of $106.90$ from $2726$ valid observations, while Shackleton Crater and its rim attain values of $107.99$ and $108.71$, respectively, each with $4828$ observations. Despite receiving approximately $44\%$ fewer observations, Haworth Crater achieves a minimum eigenvalue comparable to those of Shackleton Crater and its rim. The South Pole-Aitken Basin target achieves a substantially higher minimum eigenvalue of $423.90$ from $2436$ observations, nearly four times that of Shackleton Crater with approximately half as many observations. These differences show that observation count alone is insufficient to characterize information along the weakest parameter direction.

The geographical distribution of the lunar targets also plays an important role in determining their information characteristics. Shackleton Crater, its rim, and Haworth Crater are located near the lunar south pole, where low solar elevation angles can restrict favorable illumination conditions and limit the diversity of accessible observation geometries. In contrast, the representative South Pole-Aitken Basin target, located farther from the pole at approximately $54^\circ$S latitude, experiences a different range of illumination and spacecraft viewing geometries, which provides more varied sensitivities to the surface parameters. These findings reinforce the motivation for an information-driven constellation design framework, in which the quality and independence of measurement sensitivities are considered alongside the frequency and availability of observations.

\subsection{Target Visibility and Observation Opportunities}
\label{sec:observation_results}

\begin{figure*}[h!]
    \centering
    \begin{subfigure}{0.95\linewidth}
        \centering
        \includegraphics[width=\linewidth,trim={0cm 0cm 0cm 0cm},clip]{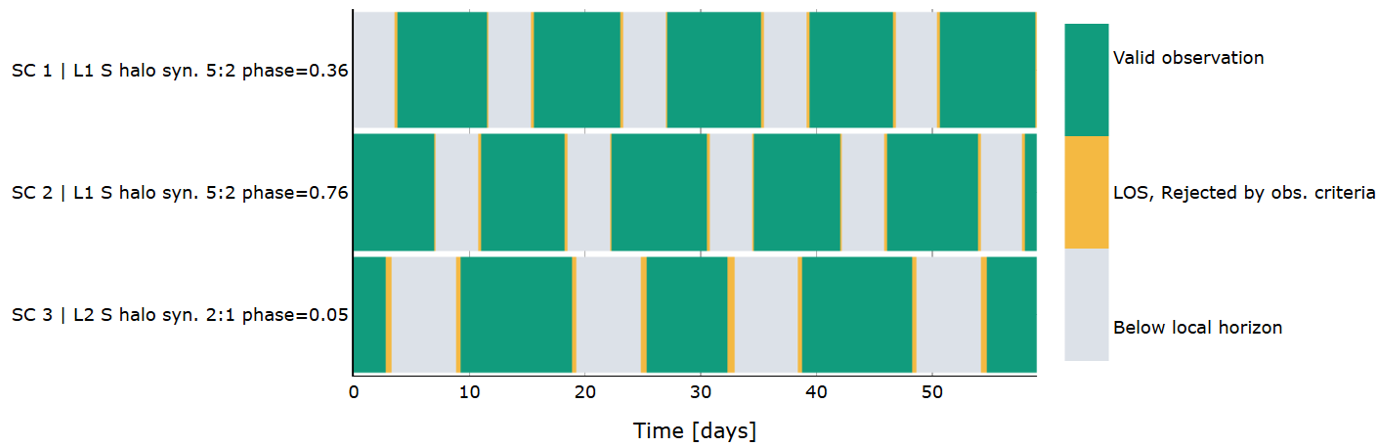}
        \caption{Three-spacecraft configuration.}
        \label{fig:sc3_same_orb_phase_greedy_orbit_LOS_shackleton}
    \end{subfigure}

    \vspace{0.3cm}

    \begin{subfigure}{0.99\linewidth}
        \centering
        \includegraphics[width=\linewidth,trim={0cm 0cm 0cm 0cm},clip]{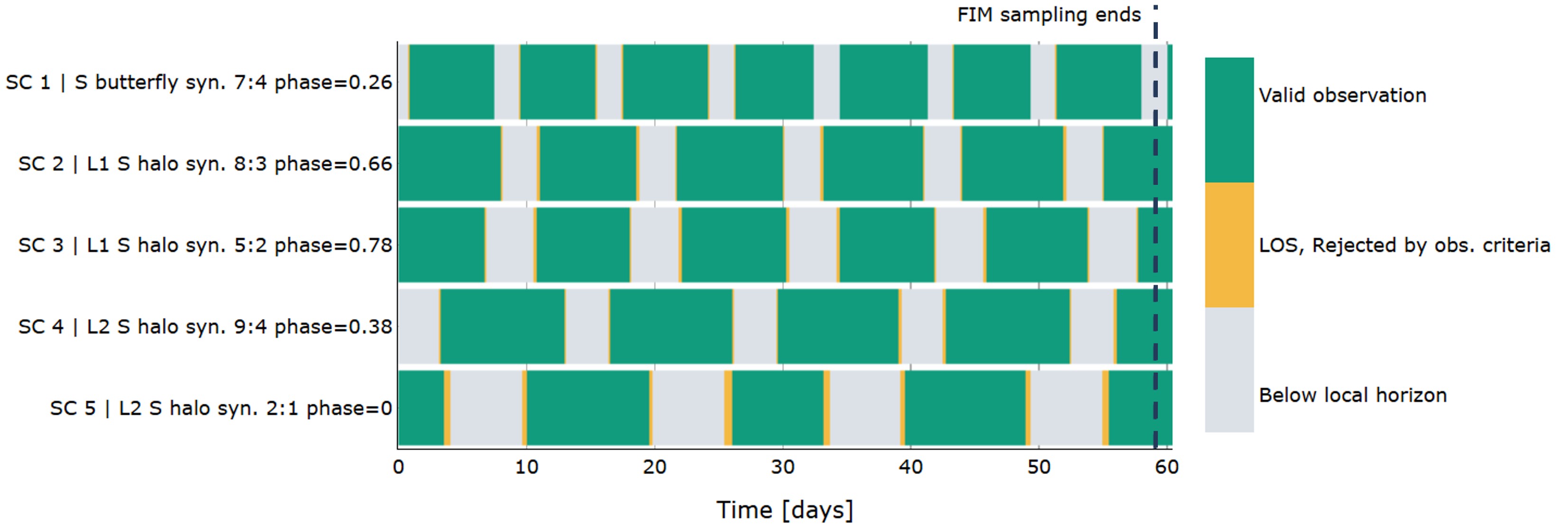}
        \caption{Five-spacecraft configuration.}
        \label{fig:sc5_same_orb_phase_greedy_orbit_LOS_shackleton}
    \end{subfigure}

    \caption{Observation timelines for  Shackleton Crater from the optimized  three- and five-spacecraft constellations, showing the intervals during which each spacecraft satisfies both the viewing and illumination criteria for valid observations. Intervals during which the target is geometrically visible but the illumination conditions fall outside     the prescribed limits are also indicated.  The dashed "FIM sampling ends" line in panel (b) sits at 59.06 days.}
    \label{fig:same_orb_phase_greedy_orbit_LOS_shackleton}
    \vspace{0pt}
\end{figure*}

The observation opportunities for Shackleton Crater from the selected three- and five-spacecraft constellations are examined in  Figs.~\ref{fig:sc3_same_orb_phase_greedy_orbit_LOS_shackleton} and  \ref{fig:sc5_same_orb_phase_greedy_orbit_LOS_shackleton}, respectively. The timelines distinguish intervals during which each spacecraft satisfies the prescribed observation criteria from those during which the target is geometrically visible but the illumination conditions fall outside the allowable limits.

These results illustrate the distinction between geometric access and the availability of useful photometric measurements. A spacecraft may have an unobstructed viewing direction toward a lunar surface region without satisfying the incidence-angle requirements imposed by the adopted measurement model. The spacecraft in each constellation provide different temporal observation opportunities as a consequence of their selected periodic orbits and initial phases. This temporal diversity is particularly relevant to lunar polar regions, where low solar elevation angles can significantly restrict favorable illumination conditions.

The observation timelines highlight the benefits of employing multiple spacecraft to improve the temporal distribution and frequency of valid observations. For the three- and five-spacecraft configurations, Shackleton Crater is geometrically visible to at least one spacecraft at every sampled epoch of the $59$-day observation horizon. This sampled  visibility is neither a design objective nor a constraint and cannot be generalized to other configurations or target locations. Within the valid observation intervals (indicated by the green regions), a total of $2,663$ and $4,828$ observation opportunities are identified for the three- and five-spacecraft configurations, respectively, at one-hour sampling intervals across the spacecraft. These observation counts are consistent with the information diagnostics presented in Fig.~\ref{fig:same_orb_phase_greedy_orbit_info-diagnostics}.

The increase in constellation size from three to five spacecraft yields an $81.3\%$ increase in the number of valid observations for Shackleton Crater. The corresponding minimum eigenvalue of the normalized Fisher information matrix increases from $68.98$ to $107.99$, representing an improvement of $56.6\%$ in the weakest information direction. The unequal gains reinforce the distinction between observation frequency and information content.


\subsection{Estimation Uncertainty and Cramer-Rao Bounds}
\label{sec:uncertainty_results}


\subsubsection{Surface-State Parameter Uncertainties}
\label{sec:parameter_uncertainty}

\begin{figure*}[h!]
    \centering
    \begin{subfigure}{0.95\linewidth}
        \centering
        \includegraphics[width=\linewidth,trim={0cm 0cm 0cm 0cm},clip]{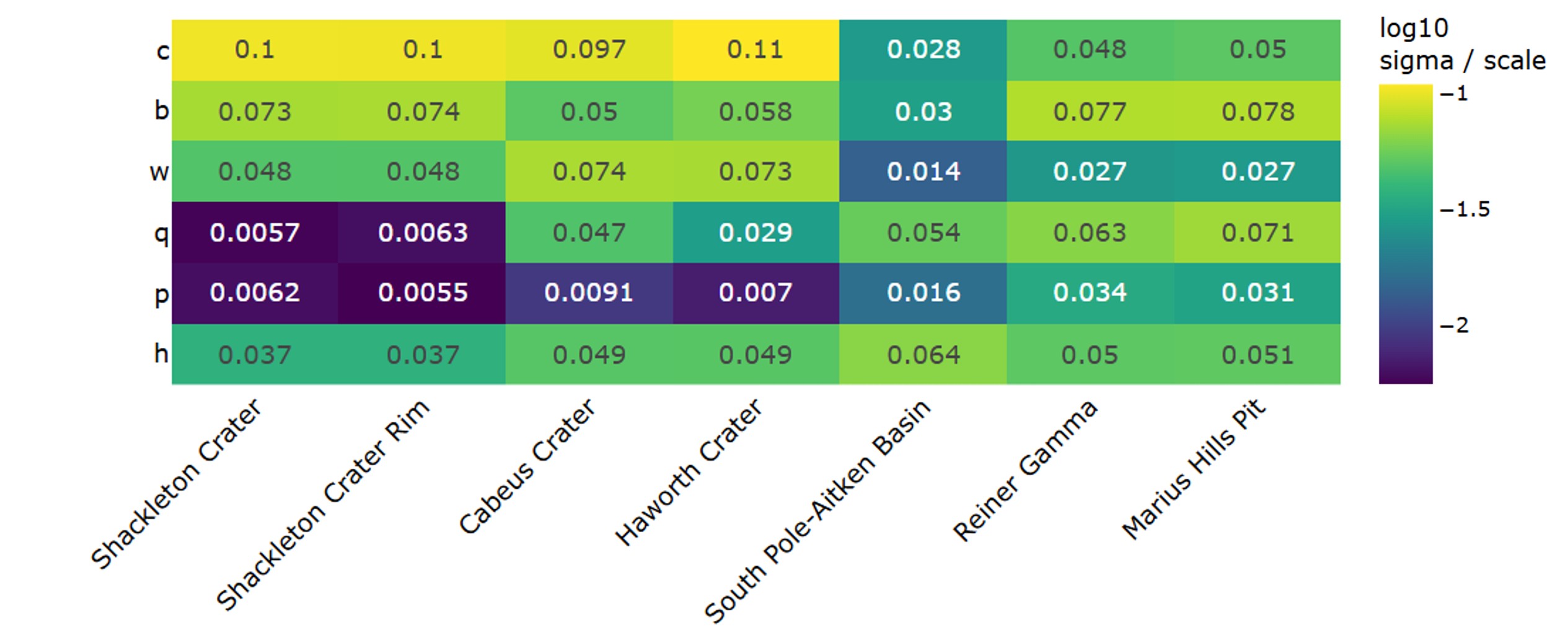}
        \caption{Three-spacecraft configuration.}
        \label{fig:sc3_same_orb_phase_greedy_orbit_crlb}
    \end{subfigure}

    \vspace{0.3cm}

    \begin{subfigure}{0.93\linewidth}
        \centering
        \includegraphics[width=\linewidth,trim={0cm 0cm 0cm 0cm},clip]{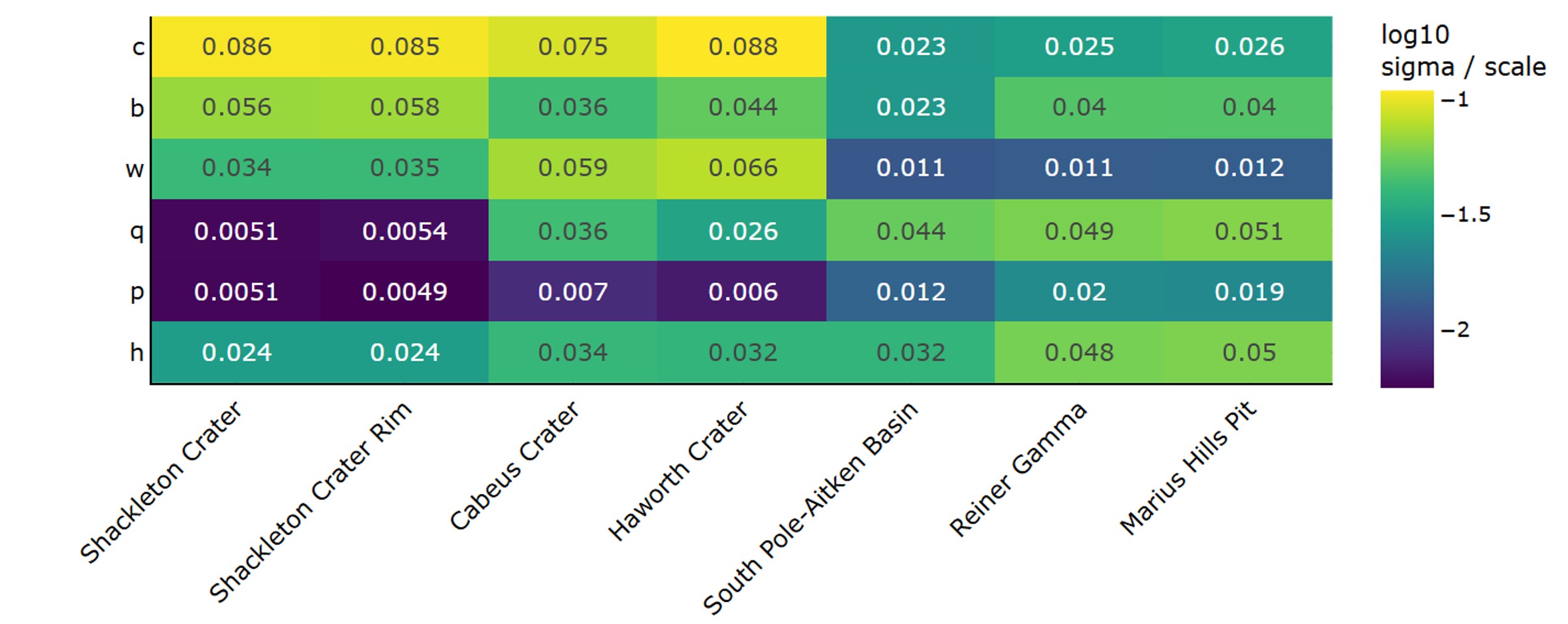}
        \caption{Five-spacecraft configuration.}
        \label{fig:sc5_same_orb_phase_greedy_orbit_crlb}
    \end{subfigure}

    \caption{Normalized Cram\'er-Rao lower bounds (CRLB) for the  surface-state parameters across the selected lunar target locations for the optimized three- and five-spacecraft constellations. The results represent the lower bounds on the $1\sigma$ estimation uncertainties derived from the accumulated Fisher information matrices over the complete observation horizon of two lunar synodic cycles ($\approx59$ days).}
    \label{fig:same_orb_phase_greedy_orbit_crlb}
    \vspace{0pt}
\end{figure*}

Figure~\ref{fig:same_orb_phase_greedy_orbit_crlb} presents the normalized $1\sigma$ uncertainty bounds for the six surface-state parameters across the selected lunar targets for the three- and five-spacecraft configurations. These bounds account for the combined contributions of range and photometric observations, including the coupling among the estimated surface-state parameters.

The normalized uncertainty bounds are converted to the original surface-state parameter scales using the diagonal scaling matrix $\mathbf{S}$ given in Eq.~\eqref{eq:parameter_scales}. For the three-spacecraft configuration, the resulting $1\sigma$ elevation uncertainty bound for Shackleton Crater is about $3.7$ m, while the corresponding bounds for the eastward and northward surface gradients, $p_j$ and $q_j$, are $0.00062$ and $0.00057$, respectively. The uncertainty bounds for the photometric parameters $w_j$, $b_j$, and $c_j$ are $0.0096$, $0.0146$, and $0.020$, respectively. In comparison, the representative target within the South Pole-Aitken Basin, which achieves a substantially higher minimum information eigenvalue, exhibits an elevation uncertainty bound of $6.36$ m. The uncertainty bounds for $p_j$ and $q_j$ are $0.0016$ and $0.0054$, respectively, while those for $w_j$, $b_j$, and $c_j$ are $0.0028$, $0.0060$, and $0.0056$, respectively. Despite its higher target-specific E-optimality score, the South Pole-Aitken Basin exhibits larger marginal uncertainty bounds in elevation and surface gradients than Shackleton Crater, but smaller bounds in the photometric parameters. A higher E-optimality score, therefore, need not imply tighter marginal uncertainty bounds for every individual parameter.



\subsubsection{Worst-Direction Estimation Uncertainty}
\label{sec:worst_direction_uncertainty}

In addition to the marginal uncertainty bounds of individual parameters, the uncertainty associated with the weakest information direction provides a measure of the limiting estimation performance for each target. For target $j$, the corresponding normalized standard-deviation bound is given by
\begin{equation}
    \sigma_{\mathrm{worst},j}
    =
    \frac{1}{\sqrt{J_{E,j}}}
    \label{eq:worst_target_uncertainty}
\end{equation}
provided that the normalized Fisher information matrix is positive definite. This quantity represents the largest principal-axis standard deviation of the Cram\'er-Rao covariance bound in the normalized parameter space \cite{kay1993fundamentals}.

\begin{figure}[h!]
    \centering
    \includegraphics[width=0.4\textwidth,trim={0cm 0cm 0cm 0cm},clip]{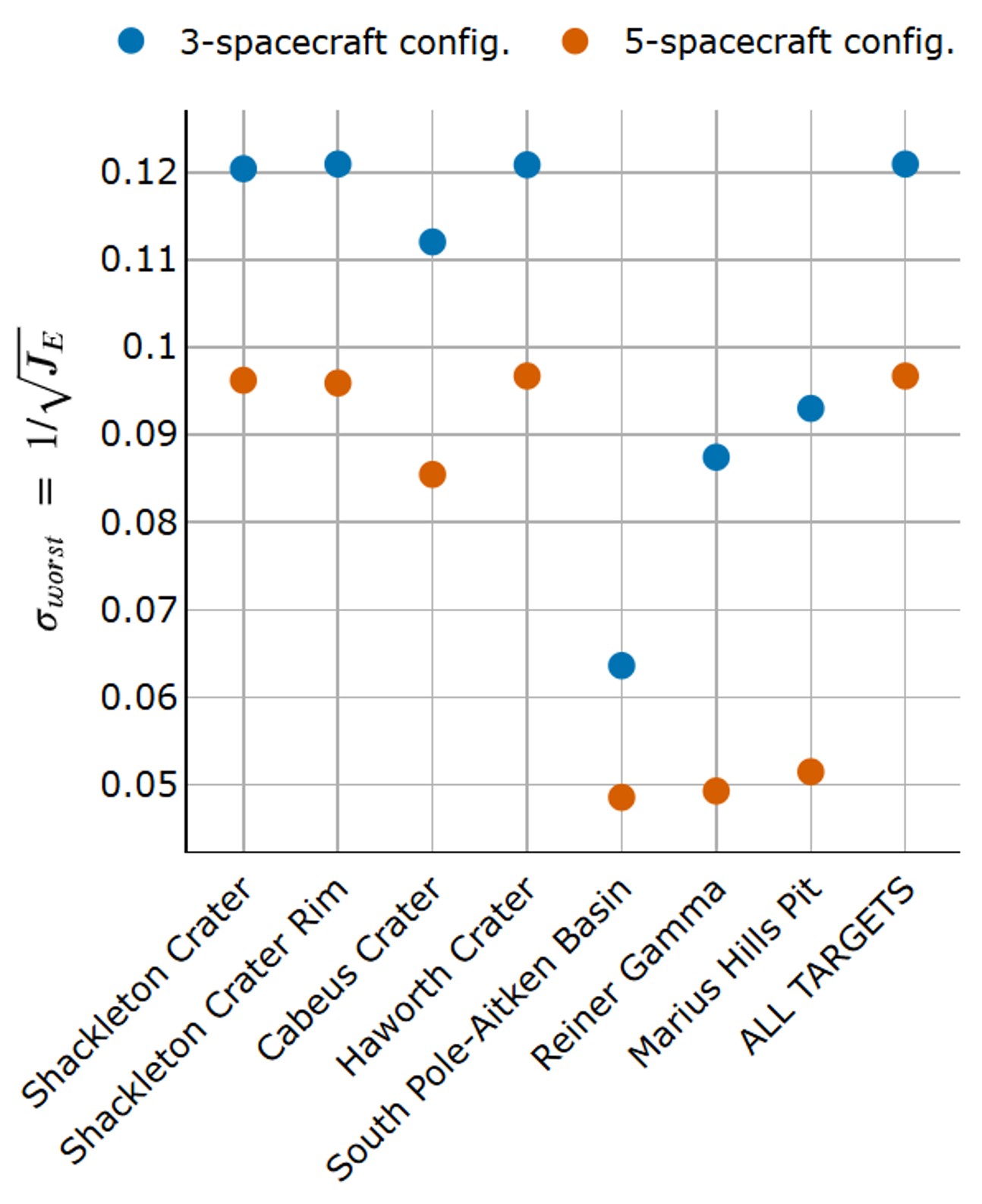}    
    \caption{Worst-direction normalized $1\sigma$ uncertainty bounds for the selected lunar surface targets for the optimized three- and five-spacecraft constellations.}
    \label{fig:same_orb_phase_greedy_orbit_worst-dir-stddev}
    \vspace{0pt}
\end{figure}

The worst-direction normalized uncertainty bounds for the individual lunar targets are presented in Fig.~\ref{fig:same_orb_phase_greedy_orbit_worst-dir-stddev} for the three- and five-spacecraft configurations. Consistent with the E-optimality results, the South Pole-Aitken Basin exhibits relatively low normalized uncertainty bounds, whereas Shackleton Crater, its rim, and Haworth Crater exhibit comparatively higher bounds, reflecting weaker information in their least-observable parameter directions.

Increasing the constellation size from three to five spacecraft reduces the worst-direction uncertainty bounds for these targets. For the South Pole-Aitken Basin, the normalized uncertainty bound decreases from $0.0636$ to $0.0486$, corresponding to a reduction of $23.7\%$. Similarly, the bound for Shackleton Crater decreases from $0.120$ to $0.0962$, representing a reduction of approximately $20\%$. These improvements reflect the increased information available along the weakest parameter directions as a consequence of the additional observation opportunities and their associated measurement sensitivities.

For the complete constellation, the worst-case normalized uncertainty bound across all selected targets is 
\begin{equation}
    \sigma_{\mathrm{worst}}
    =
    \max_j \; \sigma_{\mathrm{worst},j}
    =
    \frac{1}{\sqrt{J_E}}
    \label{eq:worst_uncertainty}
\end{equation}
and therefore, maximizing the constellation E-optimality score is equivalent to minimizing the largest normalized principal-axis uncertainty bound across the selected lunar targets. This relationship provides a direct statistical interpretation of the adopted optimization objective, which targets the limiting estimation performance across all targets. These uncertainty bounds should be interpreted as local statistical limits on estimation precision rather than demonstrated surface-reconstruction accuracy.

\subsection{Comparative Analysis of Constellation Architectures}
\label{sec:comparative_architectures}

While the preceding analysis focuses on the detailed information and uncertainty characteristics of the selected three- and five-spacecraft constellations, this subsection extends the investigation to alternative high-performing architectures and different constellation sizes. The objective is to examine the diversity of orbital architectures capable of achieving comparable information content, identify recurring characteristics among the top candidates, and assess the influence of constellation size on the achievable estimation performance.

\subsubsection{Candidate Rankings and Architectural Diversity}
\label{sec:candidate_rankings}

The four highest-ranked constellation candidates (labeled R1 through R4) for constellation sizes from two to five spacecraft are presented in Tables~\ref{tab:2sc-config},~\ref{tab:3sc-config},~\ref{tab:4sc-config},~\ref{tab:5sc-config}. In addition to the constellation E-optimality score, $J_E$, the tables report the mean observation range, the total number of valid observations across all selected lunar targets, the sum of the target-specific minimum information eigenvalues, and the orbital characteristics of the constituent spacecraft.

\begin{table*}[h!]
\centering
\caption{Top four ranked two-spacecraft architectures based on the E-optimality criterion.}
\label{tab:2sc-config}
\renewcommand{\tabularxcolumn}[1]{m{#1}}
\renewcommand{\arraystretch}{1.3}
\setlength{\tabcolsep}{2mm}

\begin{tabularx}{0.96\linewidth}{
    >{\centering\arraybackslash}m{10mm}
    >{\centering\arraybackslash}m{12mm}
    >{\centering\arraybackslash}m{17mm}
    >{\centering\arraybackslash}m{20mm}
    >{\centering\arraybackslash}m{26mm}
    >{\raggedright\arraybackslash}X}
\toprule
\parbox[c][11mm][c]{10mm}{\centering\bfseries Rank} &
\parbox[c][11mm][c]{12mm}{\centering\bfseries $J_E$} &
\parbox[c][11mm][c]{17mm}{\centering\bfseries Mean range (km)} &
\parbox[c][11mm][c]{20mm}{\centering\bfseries Total valid observations} &
\parbox[c][11mm][c]{26mm}{\centering\bfseries Sum target min. eigenvalues} &
\parbox[c][11mm][c]{\linewidth}{\raggedright\bfseries Orbits} \\ 
\midrule
    1 &
  40.96 &
  71141 &
  7298 &
  459.09 &
  L1 S Halo syn. 5:2 phase 0.24,   \newline      L2 S Halo syn. 2:1 phase 0.05 \\  \midrule
  2 &
  40.89 &
  71192 &
  7321 &
  485.77 &
  L1 S Halo syn. 5:2 phase 0.69,   \newline      L2 S Halo syn. 2:1 phase 0.96 \\ \midrule
  3 &
  40.80 &
  71183 &
  7302 &
  451.99 &
  L1 S Halo syn. 5:2 phase 0.72,   \newline      L2 S Halo syn. 2:1 phase 0.05 \\ \midrule 
  4 &
  40.70 &
  71174 &
  7303 &
  450.64 &
  L1 S Halo syn. 5:2 phase 0.72,   \newline      L2 S Halo syn. 2:1 phase 0.04 \\ \bottomrule
\end{tabularx}
\end{table*}

\begin{table*}[h!]
\centering
\caption{Top four ranked three-spacecraft architectures based on the E-optimality criterion.}
\label{tab:3sc-config}
\renewcommand{\tabularxcolumn}[1]{m{#1}}
\renewcommand{\arraystretch}{1.3}
\setlength{\tabcolsep}{2mm}
\begin{tabularx}{0.96\linewidth}{
    >{\centering\arraybackslash}m{10mm}
    >{\centering\arraybackslash}m{12mm}
    >{\centering\arraybackslash}m{17mm}
    >{\centering\arraybackslash}m{20mm}
    >{\centering\arraybackslash}m{26mm}
    >{\raggedright\arraybackslash}X}
\toprule
\parbox[c][11mm][c]{10mm}{\centering\bfseries Rank} &
\parbox[c][11mm][c]{12mm}{\centering\bfseries $J_E$} &
\parbox[c][11mm][c]{17mm}{\centering\bfseries Mean range (km)} &
\parbox[c][11mm][c]{20mm}{\centering\bfseries Total valid observations} &
\parbox[c][11mm][c]{26mm}{\centering\bfseries Sum target min. eigenvalues} &
\parbox[c][11mm][c]{\linewidth}{\raggedright\bfseries Orbits} \\
\midrule 
    1  &
  68.37 &
  71670 &
  11342 &
  778.93 &
  L1 S Halo syn. 5:2 phase 0.36,   \newline      L1 S Halo syn. 5:2 phase 0.76, \newline      L2 S Halo syn. 2:1 phase 0.05 \\ \midrule 
  2 &
  68.00 &
  71846 &
  11328 &
  704.35 &
  L1 S Halo syn. 5:2 phase 0.13,   \newline      L1 S Halo syn. 5:2 phase 0.18, \newline      L2 S Halo syn. 2:1 phase 0.00 \\ \midrule 
  3 &
  67.18 &
  71512 &
  11332 &
  724.08 &
  L1 S Halo syn. 5:2 phase 0.19,   \newline      L1 S Halo syn. 5:2 phase 0.72, \newline      L2 S Halo syn. 2:1 phase 0.03 \\ \midrule 
  4 &
  65.81 &
  71323 &
  11621 &
  780.63 &
  L1 S Halo syn. 8:3 phase 0.68,   \newline      L1 S Halo syn. 5:2 phase 0.74, \newline      L2 S Halo syn. 2:1 phase 0.95 \\ \bottomrule 
\end{tabularx}
\end{table*}

\begin{table*}[h!]
\centering
\caption{Top four ranked four-spacecraft architectures based on the E-optimality criterion.}
\label{tab:4sc-config}
\renewcommand{\tabularxcolumn}[1]{m{#1}}
\renewcommand{\arraystretch}{1.3}
\setlength{\tabcolsep}{2mm}
\begin{tabularx}{0.96\linewidth}{
    >{\centering\arraybackslash}m{10mm}
    >{\centering\arraybackslash}m{12mm}
    >{\centering\arraybackslash}m{17mm}
    >{\centering\arraybackslash}m{20mm}
    >{\centering\arraybackslash}m{26mm}
    >{\raggedright\arraybackslash}X}
\toprule
\parbox[c][11mm][c]{10mm}{\centering\bfseries Rank} &
\parbox[c][11mm][c]{12mm}{\centering\bfseries $J_E$} &
\parbox[c][11mm][c]{17mm}{\centering\bfseries Mean range (km)} &
\parbox[c][11mm][c]{20mm}{\centering\bfseries Total valid observations} &
\parbox[c][11mm][c]{26mm}{\centering\bfseries Sum target min. eigenvalues} &
\parbox[c][11mm][c]{\linewidth}{\raggedright\bfseries Orbits} \\
\midrule 
    1 &
  90.47 &
  70422 &
  15256 &
  1298.95 &
  L1 S Halo syn. 3:1 phase 0.40,   \newline      L1 S Halo syn. 5:2 phase 0.77, \newline      L2 S Halo syn. 2:1 phase 0.64, \newline      L2 S Halo syn. 2:1 phase 0.93 \\ \midrule 
 2 &
  87.75 &
  72118 &
  15820 &
  985.07 &
  L1 S Halo syn. 8:3 phase 0.95,   \newline      L1 S Halo syn. 5:2 phase 0.19, \newline      L1 S Halo syn. 5:2 phase 0.88, \newline      L2 S Halo syn. 2:1 phase 0.00 \\ \midrule 
 3 &
  87.12 &
  71672 &
  15921 &
  943.89 &
  L1 S Halo syn. 8:3 phase 0.09,   \newline      L1 S Halo syn. 5:2 phase 0.15, \newline      L1 S Halo syn. 5:2 phase 0.20, \newline      L2 S Halo syn. 2:1 phase 0.96 \\ \midrule 
  4 &
  86.87 &
  71730 &
  15908 &
  971.07 &
  L1 S Halo syn. 8:3 phase 0.09,   \newline      L1 S Halo syn. 5:2 phase 0.20, \newline      L1 S Halo syn. 5:2 phase 0.88, \newline      L2 S Halo syn. 2:1 phase 0.96 \\ \bottomrule  
\end{tabularx}
\end{table*}

\begin{table*}[h!]
\centering
\caption{Top four ranked five-spacecraft architectures based on the E-optimality criterion.}
\label{tab:5sc-config}
\renewcommand{\tabularxcolumn}[1]{m{#1}}
\renewcommand{\arraystretch}{1.3}
\setlength{\tabcolsep}{2mm}
\begin{tabularx}{0.96\linewidth}{
    >{\centering\arraybackslash}m{10mm}
    >{\centering\arraybackslash}m{12mm}
    >{\centering\arraybackslash}m{17mm}
    >{\centering\arraybackslash}m{20mm}
    >{\centering\arraybackslash}m{26mm}
    >{\raggedright\arraybackslash}X}
\toprule
\parbox[c][11mm][c]{10mm}{\centering\bfseries Rank} &
\parbox[c][11mm][c]{12mm}{\centering\bfseries $J_E$} &
\parbox[c][11mm][c]{17mm}{\centering\bfseries Mean range (km)} &
\parbox[c][11mm][c]{20mm}{\centering\bfseries Total valid observations} &
\parbox[c][11mm][c]{26mm}{\centering\bfseries Sum target min. eigenvalues} &
\parbox[c][11mm][c]{\linewidth}{\raggedright\bfseries Orbits} \\
\midrule 
    1 &
  106.90 &
  66508 &
  20107 &
  1673.15 &
  S Butterfly syn. 7:4 phase 0.26,\newline L1 S Halo syn. 8:3 phase 0.66, \newline  L1 S Halo syn. 5:2 phase 0.78, \newline L2 S Halo syn. 9:4 phase 0.38, \newline L2 S Halo syn. 2:1 phase 0.00 \\ \midrule 
  2 &
  104.58 &
  62267 &
  16344 &
  1249.40 &
  N Butterfly syn. 3:2 phase   0.54,\newline      S Butterfly syn. 3:2 phase 0.55,\newline      L1 S Halo syn. 5:2 phase 0.17, \newline      L2 S Halo syn. 2:1 phase 0.02, \newline      L2 S Halo syn. 2:1 phase 0.59 \\ \midrule 
  3 &
  101.03 &
  66906 &
  20420 &
  1599.45 &
  S Butterfly syn. 7:4 phase   0.26,\newline      L1 S Halo syn. 8:3 phase 0.66, \newline      L1 S Halo syn. 8:3 phase 0.78, \newline      L2 S Halo syn. 9:4 phase 0.38, \newline      L2 S Halo syn. 2:1 phase 0.00 \\ \midrule 
  4 &
  100.97 &
  63530 &
  19150 &
  1733.56 &
  S Butterfly syn. 5:3 phase   0.65,\newline      S Butterfly syn. 3:2 phase 0.93,\newline      L1 S Halo syn. 5:2 phase 0.11, \newline      L1 S Halo syn. 5:2 phase 0.28, \newline      L2 S Halo syn. 2:1 phase 0.97 \\ \bottomrule 
\end{tabularx}
\end{table*}

Several recurring orbital characteristics are observed among the highest-ranked candidates. The southern $L_2$ halo orbit with a $2{:}1$ synodic resonance occurs in all 16 architectures presented in Tables~\ref{tab:2sc-config}--\ref{tab:5sc-config}, while the southern $L_1$ halo orbit with a $5{:}2$ synodic resonance occurs in 15. All 16 architectures include southern halo orbits in both the $L_1$ and $L_2$ regions. These frequencies are specific to the retained candidates and do not establish the general superiority of the corresponding orbits.

For the two-spacecraft case, all four candidates employ the same combination of southern $L_1$ and $L_2$ halo orbits, differing in their initial phases. Their E-optimality scores range from $40.70$ to $40.96$, with the fourth-ranked candidate exhibiting a score $0.6\%$ lower than that of the R1 candidate. Thus, multiple initial phase arrangements of the same pair of periodic orbits achieve comparable information performance over the adopted observation horizon. For the three-spacecraft case, the three best candidates employ a similar combination of periodic orbits but differ in their initial phase arrangements. Despite these differences, the E-optimality score of R2 is just $0.54\%$ lower than that of R1. This result illustrates that substantially different relative phasing arrangements within the same orbital architecture can yield comparable information performance. The four-spacecraft case exhibits greater variation in orbit selection and spacecraft allocation. The R1 candidate achieves both the highest constellation E-optimality score and the largest sum of target-specific minimum information eigenvalues despite fewer valid observations than the other three candidates.

\begin{figure*}[h!]
    \centering
    \begin{subfigure}{0.49\textwidth}
        \centering
        \includegraphics[width=\linewidth,trim={0cm 0cm 0cm 0cm},clip]{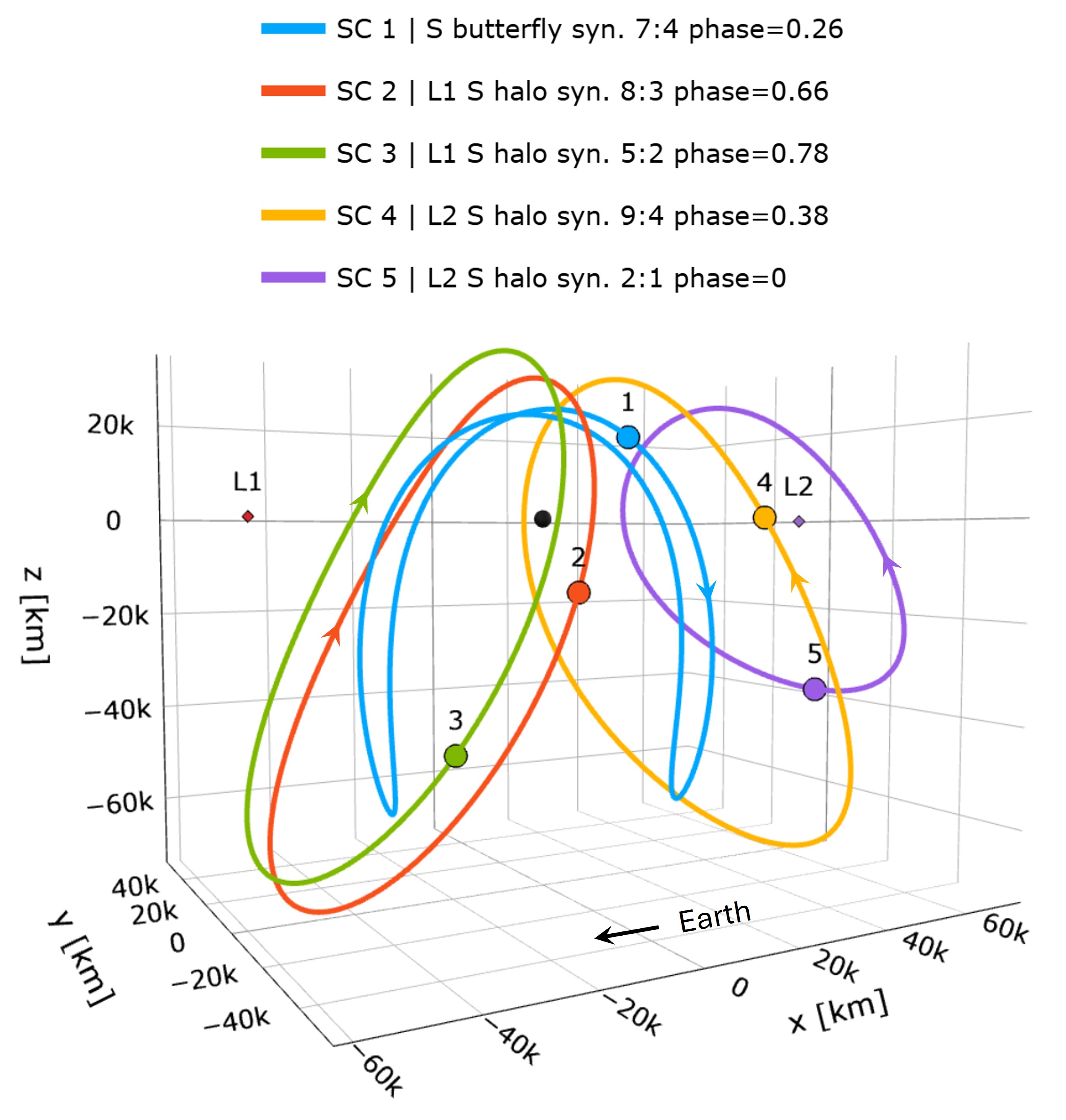}
        \caption{R1: $J_E = 106.90$.}
        \label{fig:sc5_same_orb_phase_greedy_R1}
    \end{subfigure}
    \hfill
    \begin{subfigure}{0.45\textwidth}
        \centering
        \includegraphics[width=\linewidth,trim={0cm 0cm 0cm 0cm},clip]{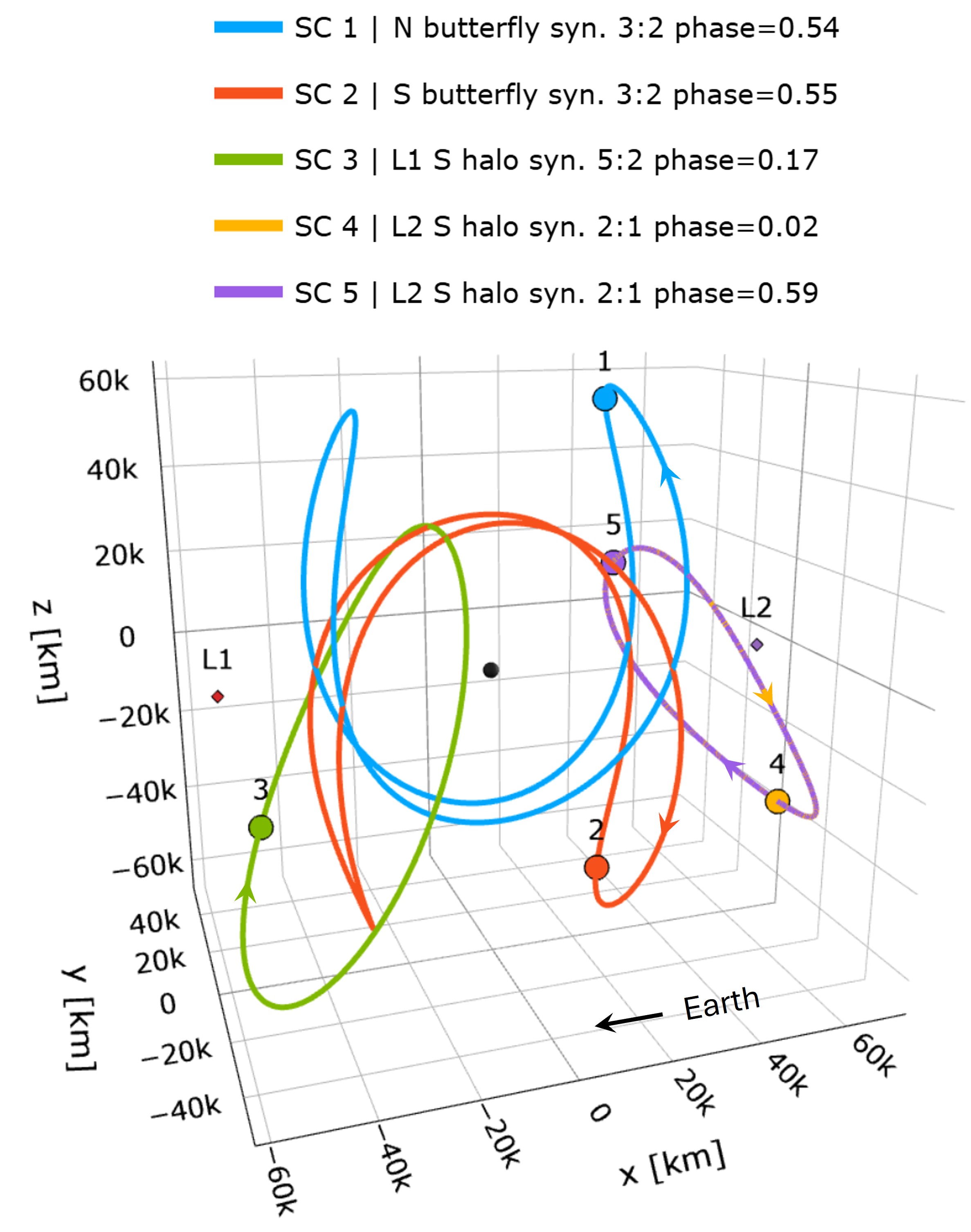}
        \caption{R2: $J_E = 104.58$.}
        \label{fig:sc5_same_orb_phase_greedy_R2}
    \end{subfigure}

    \vspace{0.3cm}

    \begin{subfigure}{0.49\textwidth}
        \centering
        \includegraphics[width=\linewidth,trim={0cm 0cm 0cm 0cm},clip]{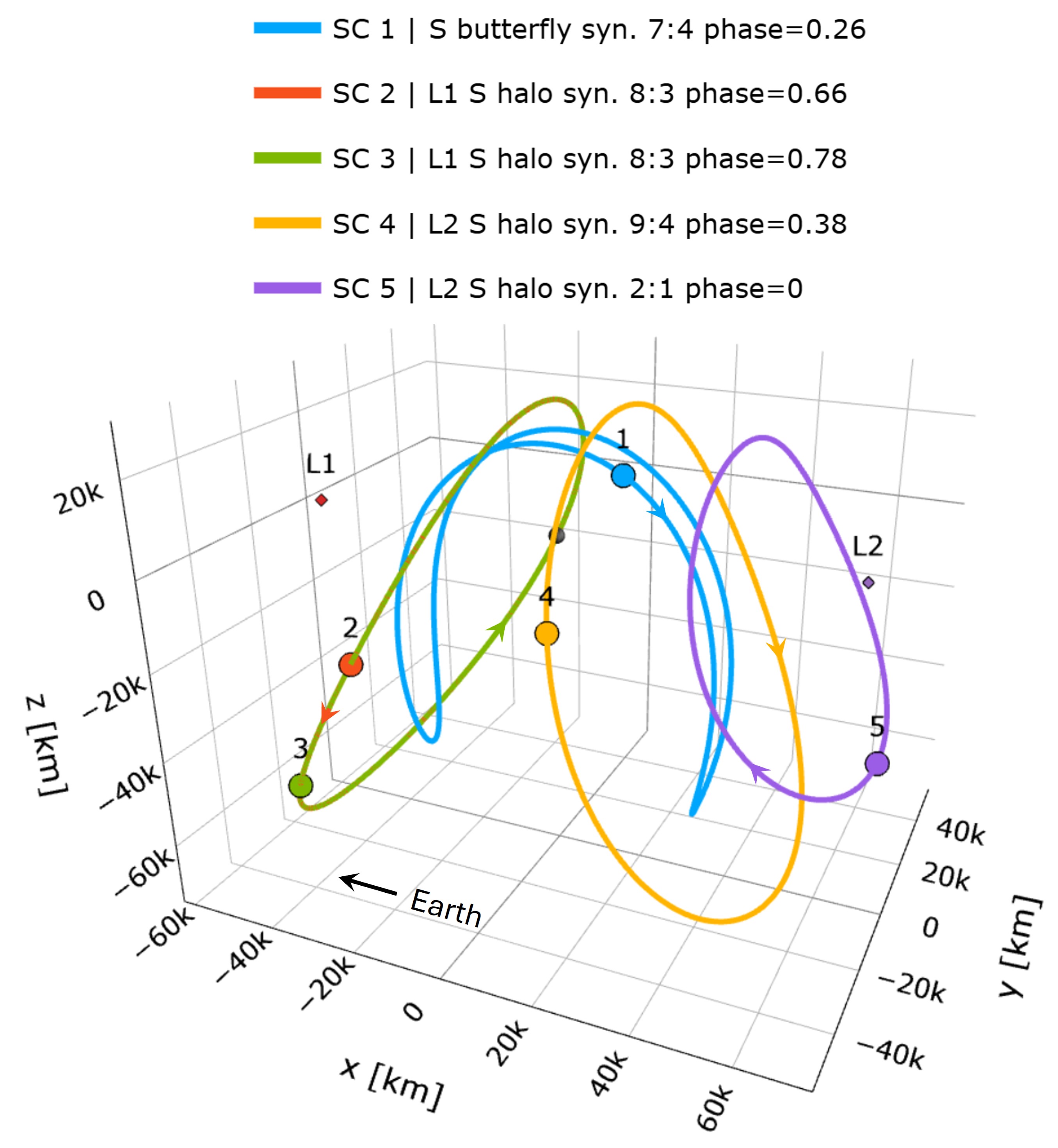}
        \caption{R3: $J_E = 101.03$.}
        \label{fig:sc5_same_orb_phase_greedy_R3}
    \end{subfigure}
    \hfill
    \begin{subfigure}{0.49\textwidth}
        \centering
        \includegraphics[width=\linewidth,trim={0cm 0cm 0cm 0cm},clip]{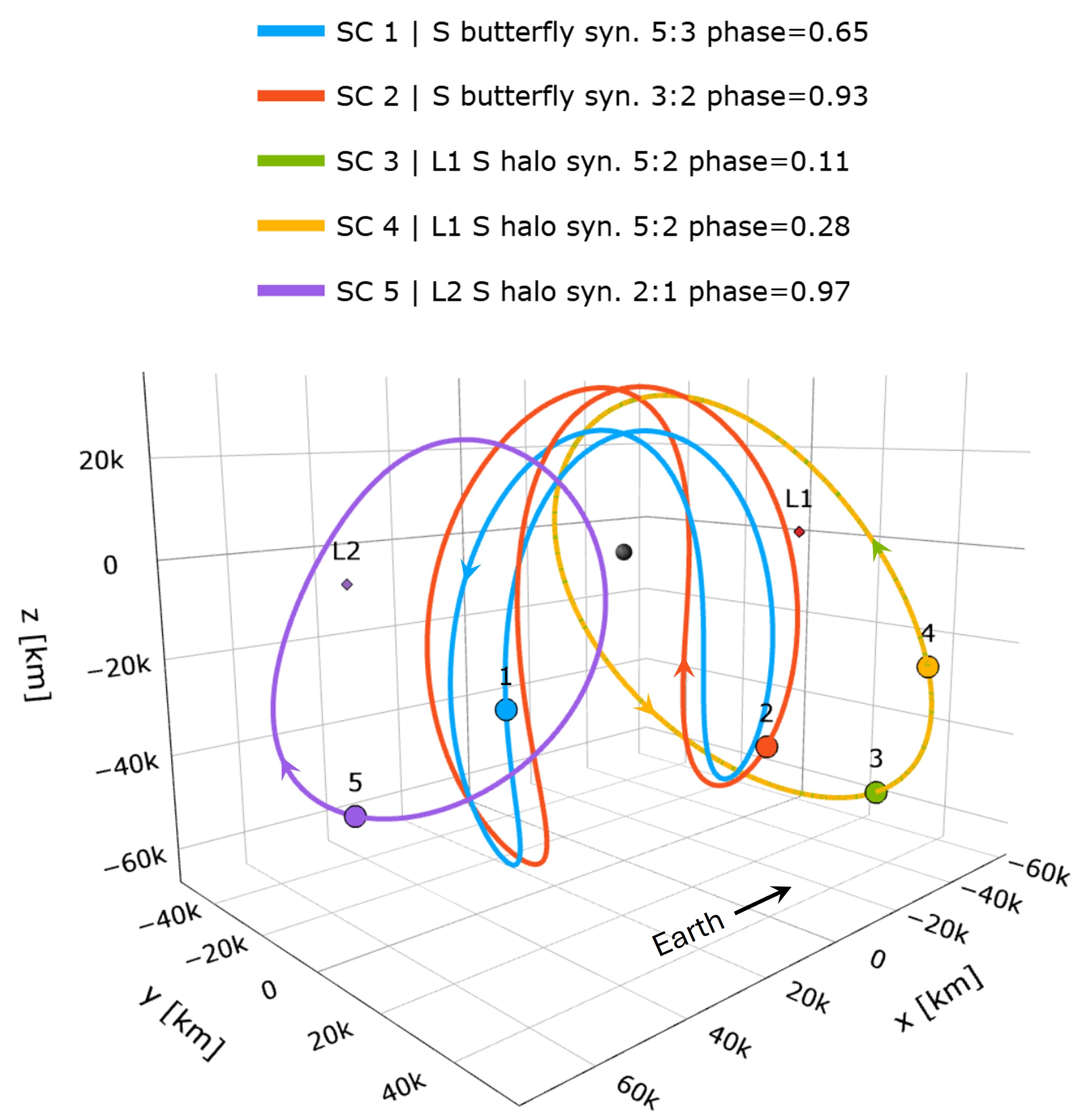}
        \caption{R4: $J_E = 100.97$.}
        \label{fig:sc5_same_orb_phase_greedy_R4}
    \end{subfigure}

    \caption{Top four ranked constellation configurations, denoted R1-R4, for the five-spacecraft constellation case, ordered according to their E-optimality values.}
    \label{fig:sc5_same_orb_phase_greedy_top4_ranked}
    \vspace{0pt}
\end{figure*}

The top four five-spacecraft architectures, denoted R1-R4, are illustrated in Fig.~\ref{fig:sc5_same_orb_phase_greedy_top4_ranked}. The candidate configurations incorporate at least one butterfly orbit in addition to southern halo orbits in the $L_1$ and $L_2$ regions, thereby extending the range of accessible observation geometries and providing opportunities to acquire information from alternative viewing directions. The E-optimality scores range from $100.97$ to $106.90$, with the fourth-ranked candidate exhibiting a score $5.5\%$ lower than that of the R1 candidate. These results illustrate the diversity of orbit families, resonances, and phase arrangements among the identified high-performing five-spacecraft architectures.

The performance metrics in Table~\ref{tab:5sc-config} further illustrate the distinction between information-based and observation-based performance measures. Among the four candidates, R1 achieves the highest E-optimality score, R2 exhibits the smallest mean observation range, R3 provides the largest number of valid observations, and R4 achieves the largest sum of target-specific minimum information eigenvalues. In particular, R2 achieves an E-optimality score $2.2\%$ lower than that of R1, despite providing $18.7\%$ fewer valid observations. Differences between the rankings based on E-optimality and those based on observation statistics are also observed for smaller constellation sizes.

The distinction between the constellation E-optimality score and the sum of target-specific minimum information eigenvalues is particularly relevant. For the five-spacecraft configuration, R4 achieves the largest sum of target-specific minimum eigenvalues of $1733.56$, compared with $1673.15$ for R1, despite exhibiting a lower constellation E-optimality score. While the sum provides an aggregate measure of the target-specific minimum eigenvalues, the adopted E-optimality criterion is governed by the least-informed target. Consequently, a larger aggregate score can coexist with weaker performance for the least-informed target.

The availability of multiple high-performing candidates is also relevant from a mission-design perspective. The retained architectures provide alternative orbit and phase combinations that can subsequently be evaluated against additional operational considerations, including transfer accessibility, stationkeeping requirements, communication geometry, and spacecraft deployment constraints. A modest reduction in information performance may therefore be acceptable if accompanied by improvements in other mission-design objectives that are not explicitly considered in the present optimization.

\subsubsection{Influence of Constellation Size on Information Content}
\label{sec:constellation_size}

\begin{figure*}[h!]
    \centering
    \begin{subfigure}{0.49\textwidth}
        \centering
        \includegraphics[width=\linewidth,trim={0cm 0cm 0cm 0cm},clip]{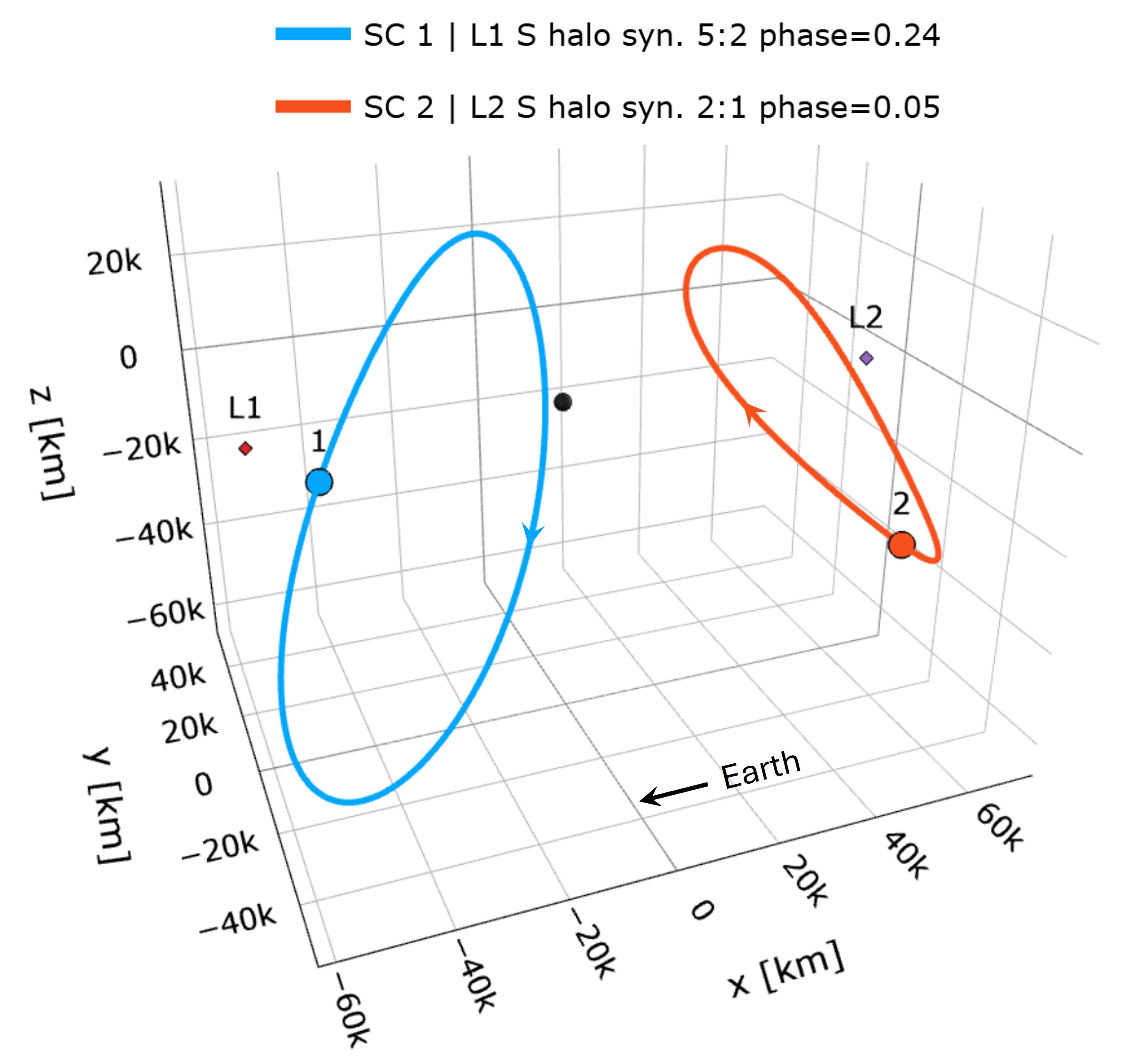}
        \caption{Two-spacecraft configuration: $J_E = 40.96$.}
        \label{fig:sc2_same_orb_phase_greedy_R1}
    \end{subfigure}
    \hfill
    \begin{subfigure}{0.49\textwidth}
        \centering
        \includegraphics[width=\linewidth,trim={0cm 0cm 0cm 0cm},clip]{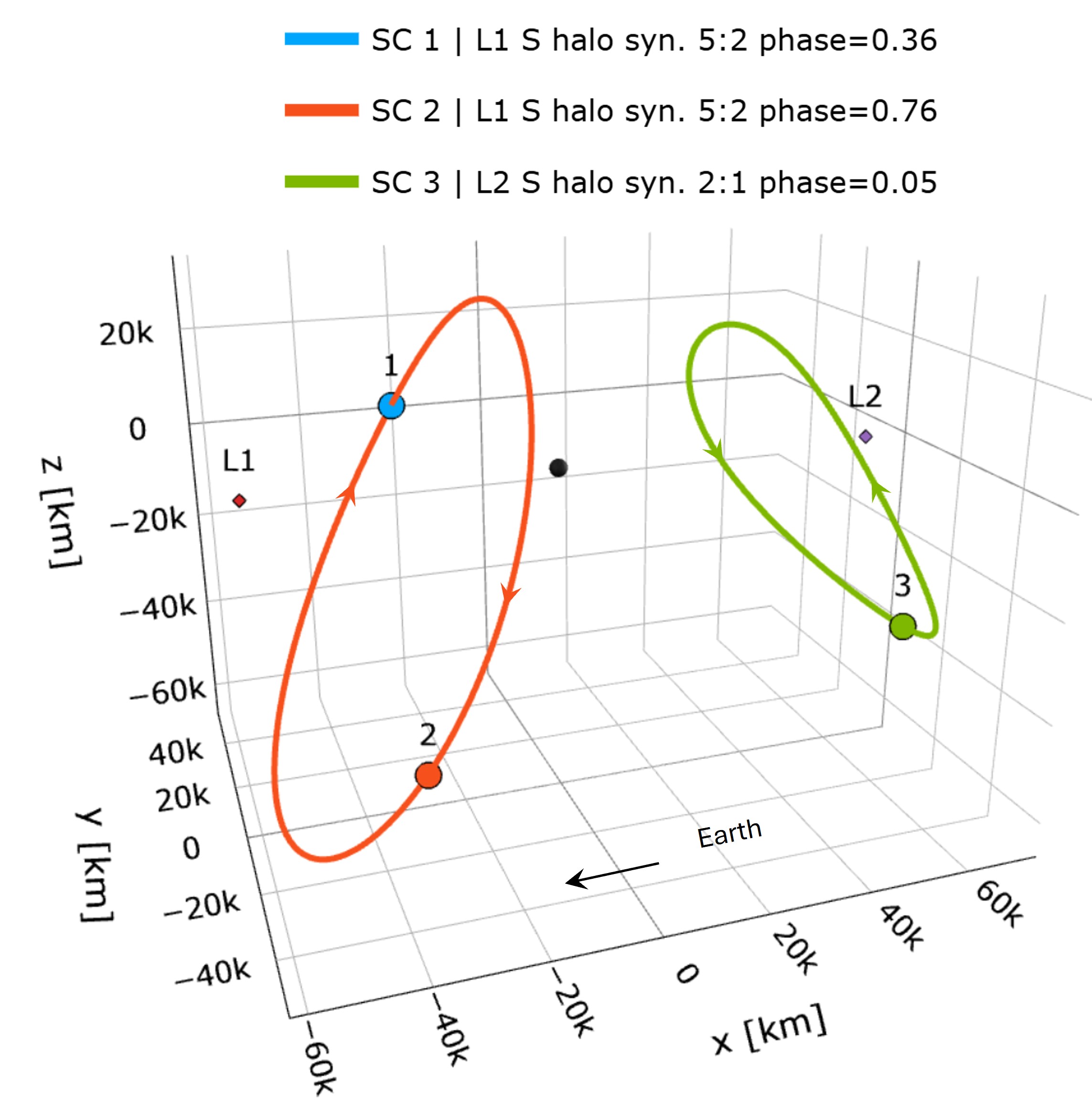}
        \caption{Three-spacecraft configuration: $J_E = 68.37$.}
        \label{fig:sc3_same_orb_phase_greedy_R1}
    \end{subfigure}

    \vspace{0.3cm}

    \begin{subfigure}{0.49\textwidth}
        \centering
        \includegraphics[width=\linewidth,trim={0cm 0cm 0cm 0cm},clip]{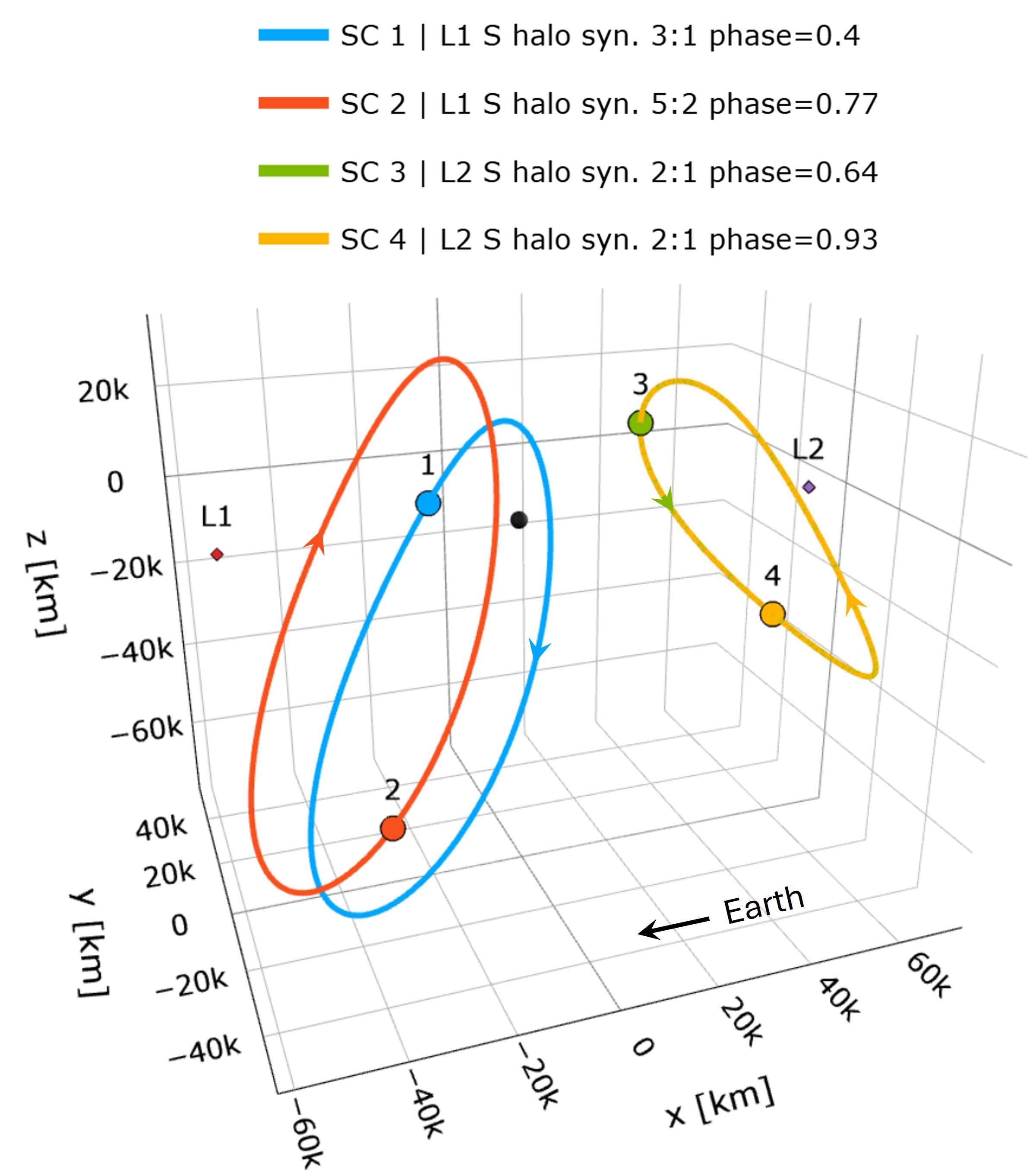}
        \caption{Four-spacecraft configuration: $J_E = 90.47$.}
        \label{fig:sc4_same_orb_phase_greedy_R1}
    \end{subfigure}
    \hfill
    \begin{subfigure}{0.49\textwidth}
        \centering
        \includegraphics[width=\linewidth,trim={0cm 0cm 0cm 0cm},clip]{Figures/SC5_same-orb_phase_greedy/R1.jpg}
        \caption{Five-spacecraft configuration: $J_E = 106.90$.}
        \label{fig:sc5_same_orb_phase_greedy_R1_1}
    \end{subfigure}

    \caption{Top-ranked constellation configurations (R1) for constellation sizes ranging from two to five spacecraft, identified by maximizing the E-optimality criterion.}
    \label{fig:same_orb_phase_greedy_R1_comparison}
    \vspace{0pt}
\end{figure*}

\begin{figure*}[h!]
    \centering
    \begin{subfigure}{0.49\textwidth}
        \centering
        \includegraphics[width=\linewidth,trim={0cm 0cm 0cm 0cm},clip]{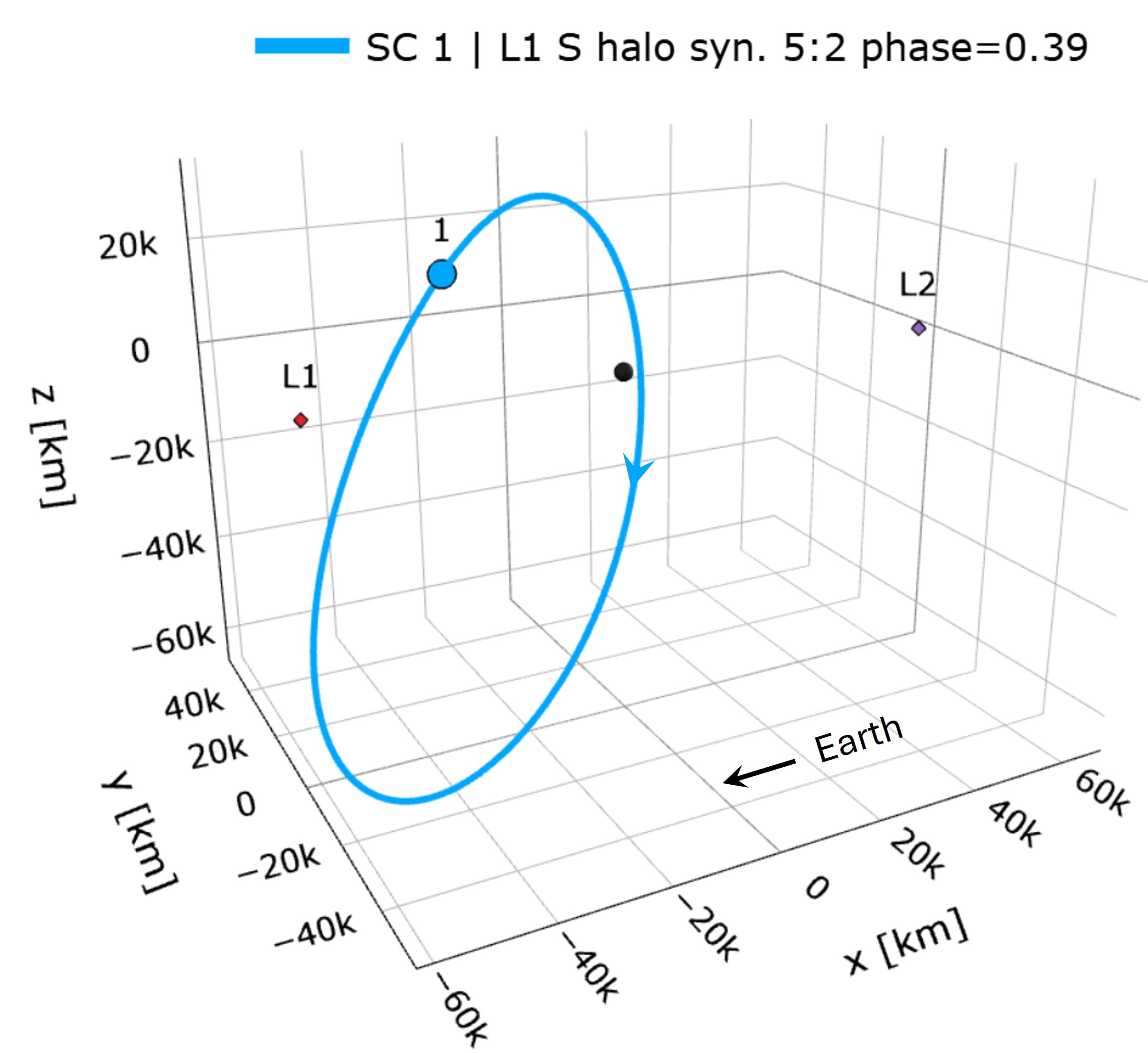}
        \caption{One-spacecraft configuration: $J_E = 11.41$.}
        \label{fig:sc1_same_orb_phase_greedy_R1}
    \end{subfigure}
    \hfill
    \begin{subfigure}{0.49\textwidth}
        \centering
        \includegraphics[width=\linewidth,trim={0cm 0cm 0cm 0cm},clip]{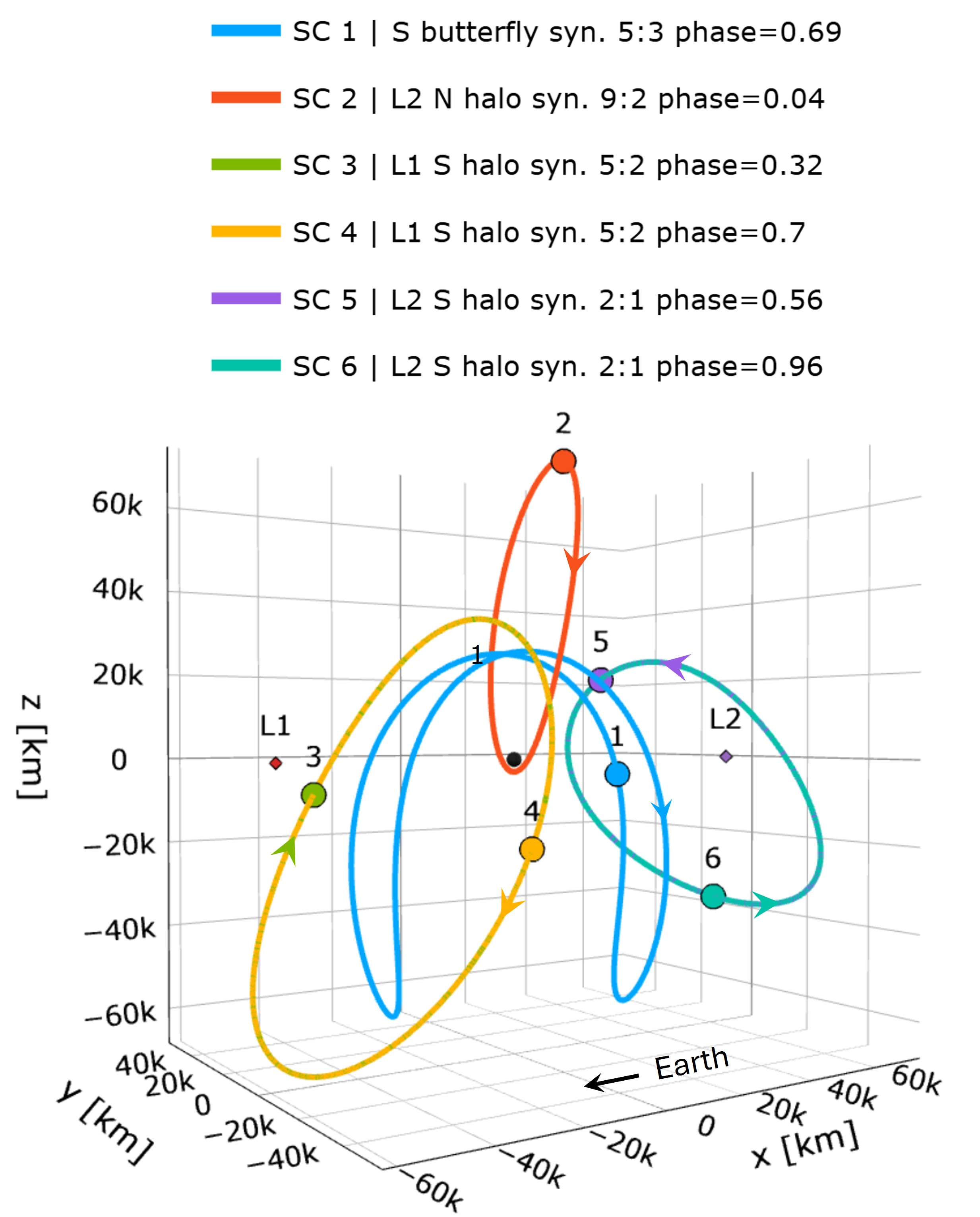}
        \caption{Six-spacecraft configuration: $J_E = 114.64$.}
        \label{fig:sc6_same_orb_phase_greedy_R1}
    \end{subfigure}
    \caption{Top-ranked constellation configurations (R1) for the one- and six- spacecraft cases, identified by maximizing the E-optimality criterion.}
    \label{fig:1-6_same_orb_phase_greedy_R1_comparison}
    \vspace{0pt}
\end{figure*}

\begin{figure*}[h!]
    \centering
    \includegraphics[width=0.6\textwidth,trim={0.2cm 0cm 0cm 0cm},clip]{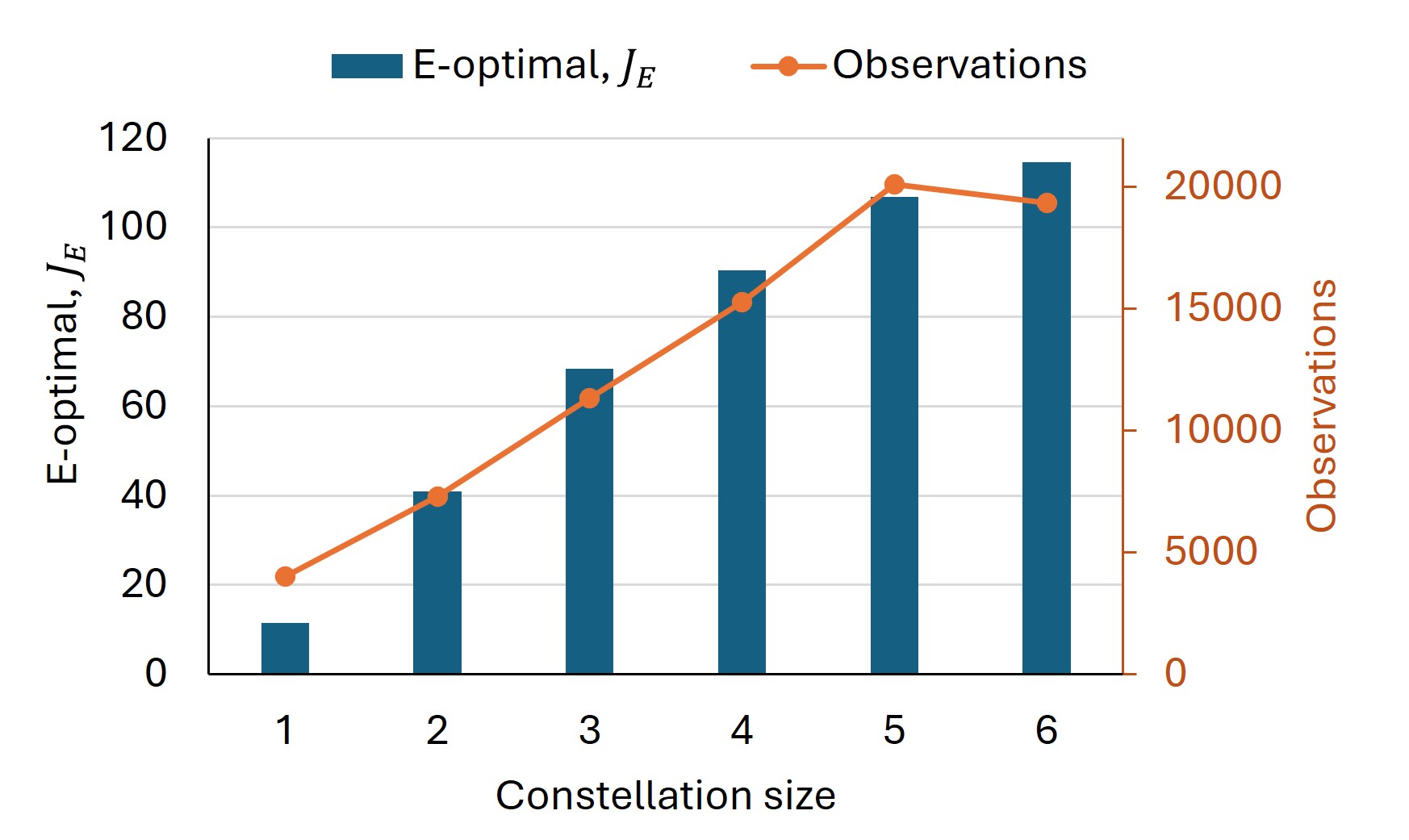}    
    \caption{Constellation E-optimality scores, $J_E$, and the total numbers of valid observations for the highest-ranked architectures comprising one to six spacecraft over two lunar synodic cycles ($\approx59$ days).}
    \label{fig:constellation_size_impact}
    \vspace{0pt}
\end{figure*}

The top-ranked architectures identified for constellation sizes ranging from one to six spacecraft are illustrated in Fig.~\ref{fig:same_orb_phase_greedy_R1_comparison} and Fig.~\ref{fig:1-6_same_orb_phase_greedy_R1_comparison}, with their corresponding constellation E-optimality scores and total numbers of valid observations summarized in Fig.~\ref{fig:constellation_size_impact}. The highest-ranked six-spacecraft configuration also incorporates a northern $L_2$ halo orbit,  potentially providing complementary measurement sensitivities through observations from alternative viewing directions. The comparison provides a quantitative assessment of the changes in orbital architecture, observation opportunities, and achievable information content with increasing constellation size.

The constellation E-optimality scores obtained for the one- through six-spacecraft configurations are $11.41$, $40.96$, $68.37$, $90.47$, $106.90$, and $114.64$, respectively. The corresponding incremental gains associated with increasing the constellation size are $29.55$, $27.41$, $22.10$, $16.43$, and $7.74$, representing relative improvements of $258.9\%$, $66.9\%$, $32.3\%$, $18.2\%$, and $7.2\%$, respectively. Although the recorded E-optimality scores increase consistently with constellation size, both the absolute and relative incremental gains decrease over the investigated range. In particular, the transition from a single-spacecraft to a two-spacecraft architecture yields the largest incremental improvement, whereas increasing the constellation size from five to six spacecraft results in a comparatively modest gain.

The total number of valid observations does not exhibit the same monotonic trend as the constellation E-optimality score. The observation count increases from $4026$ for the single-spacecraft configuration to $20107$ for the five-spacecraft configuration, before decreasing to $19325$ for the six-spacecraft configuration. Despite providing $3.9\%$ fewer valid observations than the five-spacecraft configuration, the six-spacecraft architecture achieves a $7.2\%$ higher E-optimality score. This result further illustrates that maximizing the number of valid observations is not necessarily equivalent to maximizing the information content along the weakest observable parameter direction. Under the adopted measurement model, a constellation with fewer observations can achieve a higher E-optimality score through a different distribution of measurement sensitivities.

Similarly, the sum of target-specific minimum information eigenvalues reported in Tables~\ref{tab:2sc-config}-\ref{tab:5sc-config} increases from $459.09$ for the two-spacecraft configuration to $778.93$, $1298.95$, and $1673.15$ for the three-, four-, and five-spacecraft configurations, respectively. Unlike the constellation E-optimality score, the largest absolute incremental gain in this aggregate metric occurs between the three- and four-spacecraft configurations. The improvement in aggregate information performance, therefore, does not necessarily follow the same trend as the improvement in the limiting information performance across the selected targets.

The improvement in constellation E-optimality can also be interpreted through the worst-case normalized estimation uncertainty defined in Eq.~\eqref{eq:worst_uncertainty}. The corresponding uncertainty bounds for the one- through six-spacecraft configurations are $0.2960$, $0.1563$, $0.1209$, $0.1051$, $0.0967$, and $0.0934$, respectively. Increasing the constellation size from one to six spacecraft therefore yields approximately a tenfold increase in E-optimality and a $68.5\%$ reduction in the worst-case normalized standard-deviation bound. However, the transition from five to six spacecraft reduces this uncertainty bound by only about $3.4\%$. The diminishing incremental gains in E-optimality are thus accompanied by progressively smaller improvements in the corresponding estimation uncertainty bounds.

It is important to note that the highest-ranked architectures are identified independently for each constellation size. They are not built by adding spacecraft to a fixed architecture. The reported differences in information content and observation counts therefore reflect the combined effects of constellation size, orbit selection, and initial phase arrangements. Furthermore, the observed diminishing marginal gains are specific to the highest-ranked solutions identified within the explored orbital design space, adopted measurement assumptions, selected lunar targets, and observation horizon. These results do not establish a general saturation limit on the achievable information content with increasing constellation size. Selecting a constellation size for an operational mission would additionally require consideration of spacecraft acquisition, deployment, and operational costs.

\subsection{Significance and Limitations}
\label{sec:significance_limitations}

The framework compares orbital architectures by the information available for estimating lunar surface properties rather than by geometric access or observation frequency alone. The retained alternatives can support subsequent trade studies involving spacecraft deployment, stationkeeping, and operational cost.

The present analysis uses periodic CR3BP solutions, idealized local surface patches without terrain-induced shadowing, prescribed summer illumination, and constant independent measurement noise. The range channel is hypothetical; a reflectance-only comparison and sensitivity analysis with respect to range uncertainty are needed to establish the dependence of the results on this assumption. Spacecraft navigation errors, instrument pointing, sensor tasking, transfer costs, inter-spacecraft separation, and stationkeeping constraints are not modeled. The uncertainty bounds are local to the nominal surface state and adopted measurement model.

The multistart greedy-and-exchange algorithm explores a subset of the orbit-phase design space and does not guarantee global optimality. Accordingly, the observed orbital selections and scaling trends are conditional on the candidate catalog, target distribution, observation horizon, and assumed sensing model.

\section{Concluding Remarks}
\label{sec:conclusions}

This study developed an information-driven framework for designing cislunar spacecraft architectures for repeated observation and characterization of lunar surface targets. Synodic-resonant periodic orbits within the Earth-Moon CR3BP were considered to exploit recurring observation geometries. A measurement model combining range and Hapke-based reflectance was formulated to characterize six topographic and photometric surface parameters. Fisher information analysis and the E-optimality criterion were employed within a multistart greedy-and-exchange optimization algorithm to identify high-performing  constellation architectures comprising one to six spacecraft from a database of resonant orbit-phase combinations.

The architectures were evaluated over two lunar synodic periods ($59.06$ days), with observation opportunities sampled at one-hour intervals. Among the top four candidates for each of the two- to five-spacecraft cases, southern $L_2$ halo orbits with $2{:}1$ synodic resonance occur in all 16 architectures, southern $L_1$ halo orbits with $5{:}2$ resonance occur in 15. Alternative orbit selections and relative phasing arrangements were also found to achieve comparable E-optimality scores. The highest-ranked architectures for larger constellation sizes exhibited greater diversity in orbit selection, incorporating additional orbit families and spacecraft viewing directions. The recorded constellation E-optimality scores increased from $11.41$ to $114.64$ across the investigated one- through six-spacecraft constellation sizes, with progressively smaller incremental gains.

The information analysis revealed substantial differences in surface-state observability across geographically distinct lunar targets. In particular, the representative South Pole-Aitken Basin target attained a higher minimum information eigenvalue than the near-polar targets despite receiving fewer valid observations. Similar trends were observed among alternative constellation architectures, highlighting the importance of measurement sensitivities and complementary observation geometries rather than observation frequency alone. The Cram\'er-Rao lower bounds further provided a statistical interpretation of the achievable surface-state estimation precision.

Overall, the proposed framework establishes a direct connection between resonant cislunar orbital dynamics and the information content of lunar surface observations, providing a quantitative basis for preliminary constellation design. The identified architectures and information trends remain conditional on the explored orbital design space, idealized surface and illumination models, and assumed measurement characteristics. Future studies may extend the framework to higher-fidelity dynamical and instrument-specific measurement models, information-driven sensor tasking, operational constraints, and nonlinear state estimation to assess the achievable surface-reconstruction accuracy.

\section*{CRediT authorship contribution statement}
\textbf{Vivek Muralidharan}: Conceptualization, Methodology, Investigation, Formal analysis, Visualization, Validation, Writing – original draft, Writing – review \& editing.
\textbf{Smriti Nandan Paul}: Conceptualization, Methodology, Investigation, Formal analysis, Validation, Writing – original draft, Writing – review \& editing.

\section*{Declaration of competing interest}
The authors declare that they have no known competing financial interests or personal relationships that could have appeared to influence the work reported in this paper.

\section*{Declaration of generative AI and AI-assisted technologies in the manuscript preparation process.}

During the preparation of this work, the authors used ChatGPT to assist with initial code development, literature exploration, and improvement of sentence structure, grammar, and clarity during manuscript preparation. After using this tool, the authors reviewed and edited the content as necessary and take full responsibility for the content of the published article.

\bibliographystyle{elsarticle-num} 
\bibliography{references}






\end{document}